\documentclass[sigconf, 9pt]{acmart}

\usepackage{subcaption}
\usepackage{xspace}
\usepackage{multirow}
\usepackage{tikz}
\usetikzlibrary{arrows.meta, positioning, calc, fit, backgrounds, shapes.geometric}
\usepackage{pgfplots}
\pgfplotsset{compat=1.18}
\usepgfplotslibrary{groupplots}

\usepackage[shortlabels]{enumitem}
\usepackage{dsfont}

\newcommand{\jrexv}[1]{}

\newcommand{\sophiav}[1]{}

\newcommand{\sizeof}[1]{\left\lvert{#1}\right\rvert}

\newcommand{\sysName}{Pr\'ecis\xspace}

\newcommand{\sysNameLong}{\textbf{PRE}fix-level \textbf{C}ompact \textbf{I}n-networking \textbf{S}ketching\xspace}

\newcommand{\pheavy}{$\mathcal{P}$-heavy\xspace}

\newcommand{\Path}{\textsc{path}\xspace}
\newcommand{\ooo}{\textsc{ooo}\xspace}
\newcommand{\jitter}{\textsc{jitter}\xspace}
\newcommand{\ignore}[1]{}

\AtBeginDocument{
  }

\IfFileExists{clean/main.tex}{\def\cleandir{clean/}}{\def\cleandir{./}}
\usepackage{import}
\graphicspath{{\cleandir}{./}}

\setcopyright{none}
\acmConference[]{}{}{}   
\begin{document}
\sloppy

\title{\sysName: Data-Plane Monitoring of Prefix-Level Performance Problems}

\author{Yufei Zheng}
\authornote{Part of this work was done while the author was a PhD student at Princeton University.}
\email{yufeizheng@umass.edu}
\affiliation{%
  \institution{University of Massachusetts Amherst}
  \streetaddress{Manning College of Information and Computer Sciences}
  \city{Amherst}
  \state{Massachusetts}
  \country{USA}
  \postcode{01003}
}

\author{David Hay}
\authornote{Part of this work was done while the author was on sabbatical at Princeton University.}
\email{dhay@cs.huji.ac.il}
\affiliation{%
  \institution{The Hebrew University of Jerusalem}
  \streetaddress{School of Computer Science and Engineering}
  \city{Jerusalem}
  \country{Israel}
  \postcode{91904}
}

\author{Huacheng Yu}
\email{yuhch123@gmail.com}
\affiliation{%
  \institution{Princeton University}
  \streetaddress{Department of Computer Science}
  \city{Princeton}
  \state{New Jersey}
  \country{USA}
  \postcode{08540}
}

\author{Jennifer Rexford}
\email{jrex@cs.princeton.edu}
\affiliation{%
  \institution{Princeton University}
  \streetaddress{Department of Computer Science}
  \city{Princeton}
  \state{New Jersey}
  \country{USA}
  \postcode{08540}
}
\renewcommand{\shortauthors}{Zheng et al.}

\begin{abstract}

Network paths often suffer from intra-flow performance problems such as path changes, packet reordering, jitter, transient loss, and delay spikes.
Pinpointing these issues at line rate is challenging: accurate diagnosis seems to demand per-flow state for all flows, yet switch memory size and memory bandwidth are both severely limited.
A key observation is that these pathologies rarely strike one flow in isolation. Flows sharing an IP prefix often share portions of their forwarding path, so even  
  when their end-to-end paths diverge (e.g., due to ECMP or multipath routing) they tend to experience the same trouble.
Building on this insight, we design compact data-plane sketches that sample flows on a per-prefix basis and flag any prefix whose traffic shows a pathological signature.
The framework is parameterized by the per-flow property and the small state needed to track it. We instantiate three such properties: path change, out-of-order
delivery, and jitter. These properties cover the most common intra-flow pathologies operators care about and rely on TCP. Our framework, however, applies to any transport whose property-defining state is observable in cleartext and can be succinctly maintained.  
Experiments on backbone traces show that our method identifies $78\%$--$96\%$ problematic prefixes while using less than $1$ MB of memory. Switch and SmartNIC prototypes demonstrate that the design fits within commodity programmable pipelines and adds negligible processing overhead.

\end{abstract}

\maketitle

\section{Introduction}

\emph{Intra-flow} pathologies such as packet reordering, jitter, and path changes drive a large share of the performance problems operators care about. When TCP packets arrive out of order, the sender treats the gap as loss and retransmits packets that were not lost, shrinking its congestion window in the process~\cite{paxson1997end}. Jitter inflates the latency that delay-sensitive applications observe, with downstream consequences for streaming and VoIP quality. Path changes are often invisible from the endpoints, yet they correlate with routing churn, load-balancer reconfigurations, and the occasional middlebox that redirects traffic. All three are inherently \emph{intra-flow}: defined by relationships between successive packets of the same flow~\cite{paxson1997end}, not by aggregate traffic volumes.

Detecting these phenomena at line rate is hard because each packet must be processed in conjunction with its predecessor(s) in the same flow. Simple packet sampling~\cite{rfc3954,phaal2001sflow} throws away exactly the successive-packet relationships these metrics depend on~\cite{pint2020}. Stateful per-flow tracking is the natural alternative but runs into data-plane memory limits: switch memory is small compared to the number of concurrent flows on high-speed links, and memory access bandwidth has not kept up with link bandwidth. Switch memory is also shared with forwarding, ACLs, and other network functions, so a monitoring task demanding per-flow state for every active flow is out of reach.

Fortunately, these performance pathologies are typically properties of a network \emph{path}: a congested link, a flaky interface, a misconfigured middlebox, or a recent route change affects every flow that crosses the offending segment, not one flow in isolation. 
Flows sharing an IP prefix often share portions of their forwarding path and thus experience the same trouble even when their end-to-end paths diverge.
\footnote{Equal-cost multi-path (ECMP) does split same-prefix flows across distinct paths, but we treat that variation as part of the signal: ECMP-induced reordering, jitter, and TTL changes surface as the same observed phenomena our system detects, so prefixes whose traffic is split across multiple bottlenecks get flagged just as routing-driven ones do.} 

Prefix-level monitoring is closely related to the well-studied problem of hierarchical heavy hitters (HHHs), which identifies IP prefixes responsible for a large share of traffic~\cite{cormode2003finding,zhang2004online}. 
Subsequent work has extended HHH techniques beyond packet counts to other volume-based metrics~\cite{manousis2022enabling}. 
Our goal, however, is different: we identify prefixes based \emph{not} on the amount of traffic they carry, but on the fraction of their flows exhibiting some within-flow pathology. 
Computing that fraction requires first observing successive packets of individual flows, so prefix-level counters alone cannot capture the underlying signal. 
The challenge is therefore to retain enough flow-level state to accurately detect the pathology while aggregating the resulting observations at the prefix level.
This suggests shifting from flow-level to prefix-level \emph{reporting}, while preserving flow-level \emph{state} to accurately capture the inherently flow-based nature of the underlying phenomena.

We propose \sysName (\sysNameLong\footnote{We use \emph{sketching} in the broad sense of compact, approximate data structures for streaming; our specific instances are hash-indexed arrays with custom eviction policies.}), a three-stage data-plane design that turns flow-level measurements into prefix-level reports at line rate (Figure~\ref{fig:arch}). 
To our knowledge, it is the first design to do so without ever materializing per-flow state for every active flow. The work most related to ours is that of Liu et al.~\cite{liu2020lean}, which proposes memory-efficient algorithms for identifying flows with high latency, or lost, reordered, and retransmitted packets, but reports at the flow level. Specifically, Stage~0 prefilters traffic from prefixes already known to be problematic, so the rest of the pipeline does not re-spend resources on them. Stage~1 keeps a bounded, hash-indexed table of per-flow records and emits a compact report on every eviction; its insertion/eviction policy is intentionally designed to turn over quickly so the table can check over many flows in turn. Stage~2 aggregates these reports at the prefix level and flags a prefix once the fraction of pathological reports crosses a threshold. 
The framework is parametric in the flow abstraction, the per-flow property to be measured, the small state Stage~1 needs to compute it, and the prefix-level threshold (\S\ref{sec:application}). 
Here, a flow need not be TCP: it can be any packet sequence for which the desired property can be computed using bounded state. However,
TCP is our primary instantiation because it represents a large fraction of observed traffic and exposes several important within-flow pathologies particularly clearly.
We instantiate \sysName on three such properties, path changes, out-of-order delivery, and jitter, which between them cover the most common within-flow pathologies operators care about; other latency-, loss-, and ordering-related metrics fit the same framework.

\textbf{Our contributions.}
We introduce \sysName for measuring prefix-level metrics efficiently at line rate. We evaluate \sysName on backbone traces at a $1$\,MB memory budget: $96\%$ (path changes), $88\%$ (jitter), and $78\%$ (reordering) of problematic prefixes are identified, at false-positive rates of $0\%$, $2\%$, and $5\%$ respectively. Finally, we build two prototypes. The first, a \emph{pipeline-model} P4/Lucid implementation on an RMT-style programmable switch~\cite{rmt} (a Tofino in our deployment), shows that \sysName's per-flow state and aggregation pipeline meet the rigid pipelining constraints required for guaranteed line-rate operation in hardware. The second, a \emph{run-to-completion} implementation on the NVIDIA BlueField-3 SmartNIC~\cite{nvidiaBF3}, shows that the same design is also efficient and practical as a software pipeline for lower-throughput targets: each ARM core processes a packet end-to-end before starting the next one, with the SmartNIC's hardware pipeline acceleration as a co-design; here per-packet CPU cycles and load balancing among the cores are what matter. Together, these implementations show that \sysName fits in $10$ Tofino pipeline stages and therefore runs at line rate on the switch\footnote{With one caveat: Stage~1 evictions are realized via packet recirculation, and we show in \S\ref{sec:p4_implementation} that this recirculation is bounded by under $1\%$ of the offered traffic.}, and that the SmartNIC prototype sustains $\sim 29$\,Mpps received at $85$\,Gbps offered with $8$ ARM cores, enough for a $100$\,Gbps VNF deployment.

The rest of the paper is organized as follows. \S\ref{sec:framework} presents the framework and the three-stage data-plane design. \S\ref{sec:application} describes three concrete instantiations: path changes, reordering, and jitter. \S\ref{sec:eval} evaluates accuracy and resource usage on backbone traces. \S\ref{sec:implementation} describes our P4 and SmartNIC implementations and characterises their per-stage cost and end-to-end throughput. \S\ref{sec:related} discusses related work.

\section{The \sysName Framework}
\label{sec:framework}

This section defines the prefix-level monitoring problem (\S\ref{sec:problem}) and presents the three-stage data-plane that solves it (\S\ref{sec:algo}). \sysName targets TCP traffic and works even if only one direction of a flow is visible at the switch. Note that this setting comes from the applications we present in \S\ref{sec:application}, not from the architecture itself.

\subsection{Problem definition}
\label{sec:problem}

\sysName operates on a per-packet basis, where each packet~$p$ belongs to a flow $f = \mathit{flow}(p)$, which we define as a sequence of packets with strictly increasing timestamps. Throughout this paper, we identify a flow by its standard five-tuple: source and destination IP addresses, source and destination ports, and IP protocol\footnote{We note that five-tuple can be reused in two different, non-simultaneous connections. Yet, in our traces this happens only in less than 1.1\% of the flows. \sysName masks most of these reuses with a timeout parameter; see \S~\ref{sec:algo:array:original}.} . Each flow is associated with a prefix $r = \mathit{prefix}(f)$, and each prefix~$r$ corresponds to a set of flows that share the same prefix.
Let $\sizeof{f}$ and $\sizeof{r}$ denote the number of packets in flow $f$ and the number of flows in prefix $r$ in the traffic trace, respectively.\footnote{$\sizeof{f}$ and $\sizeof{r}$ appear only in the definition of pathological prefixes; \sysName never computes them directly.}

Each flow is assigned a numerical score $\mathcal{P}(f)$ that captures a property of interest. We convert this score into a Boolean indicator using a threshold~$\alpha$: a flow $f$ \emph{satisfies the property}, or is \emph{$\mathcal{P}$-heavy}, if $\mathcal{P}(f) \geq \alpha$.

Next, we aggregate our \pheavy flow measurements to the prefix level. A simple aggregation might be misleading for two reasons.

First, a small flow can become \pheavy due to a single transient event (e.g., one out-of-order packet, or one anomalous interarrival gap). This may distort the per-prefix measurements. Thus, we distinguish between small and non-small flows, where non-small flows have at least $s_f$ packets. When deciding if a prefix is \pheavy, we consider only non-small flows. The parameter $s_f$ can be configured specifically for the property $\mathcal{P}$ we are interested in.

Second, the prefix itself might be too small, in terms of the number of flows or the total number of packets, and therefore, we do not have enough information to decide whether it is \pheavy.
To capture this, we define a \emph{non-small prefix} to be a prefix with either at least $x$ flows or at least $x\cdot s_f$ packets in total.

To define a \pheavy prefix, we introduce another threshold $\beta$. A prefix $r$ is then \pheavy if $r$ is non-small and the ratio of non-small \pheavy flows in $r$ to $|r|$ is at least $\beta$.
A prefix $r$ is \emph{benign} if the ratio of all \pheavy flows in $r$ (small or not) to $|r|$ is less than $\beta$.
All other prefixes are neither benign nor \pheavy. This \emph{gray zone} is intentional, and it includes, for example, small prefixes with a high fraction of \pheavy non-small flows, and prefixes whose only \pheavy flows are small. 

Our goal is to report all $\mathcal{P}$-heavy prefixes and none of the benign prefixes; prefixes in the gray zone can be reported either way. This is captured by the following performance metrics: (i) \emph{true positive rate} is the ratio between  $\mathcal{P}$-heavy prefixes that are reported and total number of \pheavy prefixes; (ii) \emph{false positive rate} is the ratio between the number of benign prefixes that are reported and all benign prefixes. 

\subsection{Three-Stage Architecture}
\label{sec:algo}

At a high level, our data-plane algorithm operates in three stages. A preliminary stage prefilters packets from already-decided \pheavy prefixes, so that it does not burden our measurment. Then, the first stage continuously measures at the flow level and generates reports that describe each flow’s behavior with respect to~$\mathcal{P}$.
In the second stage, these reports are aggregated at the prefix level to identify and report prefixes exhibiting abnormal behavior.

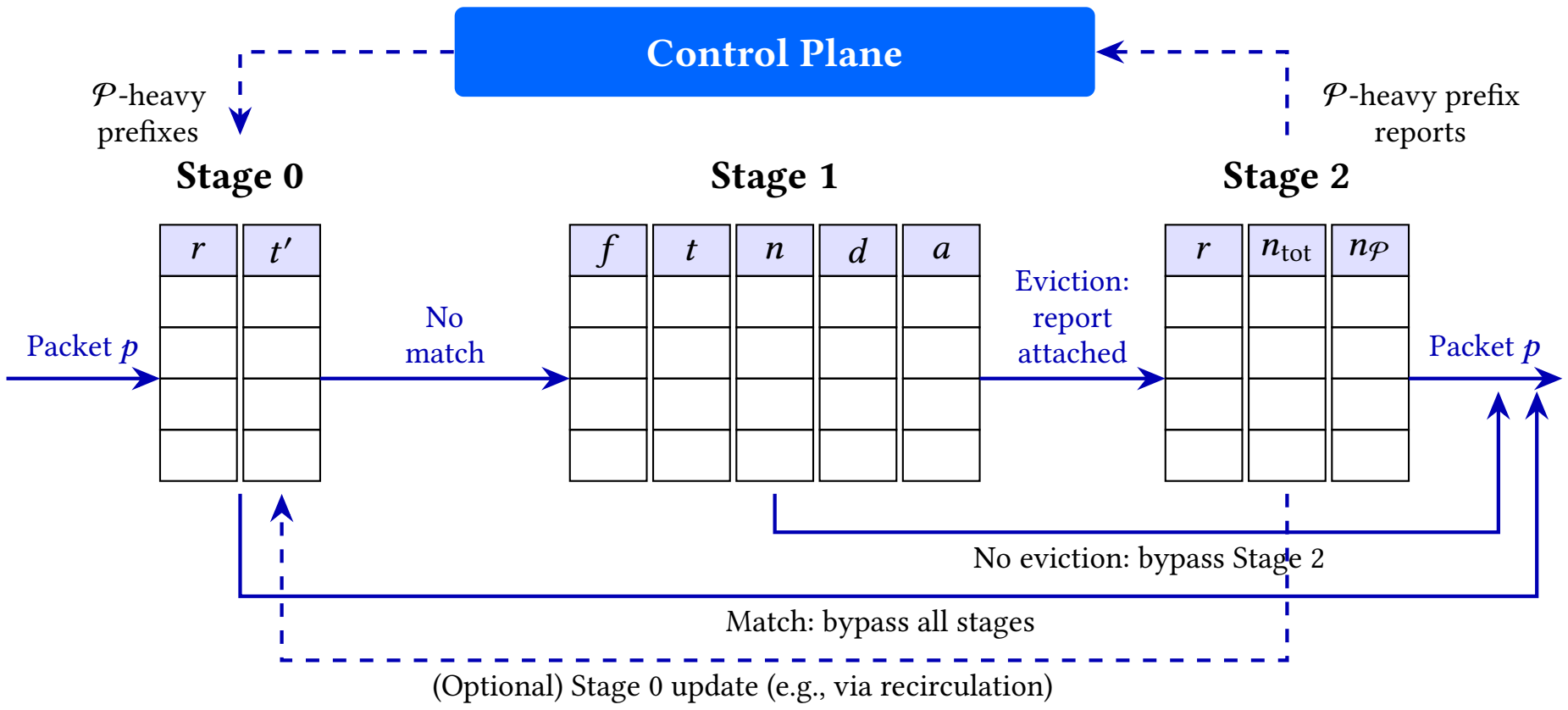
\begin{figure*}[t]
\centering
\begin{tikzpicture}[
  >={Stealth[length=2mm,width=1.6mm]},
  font=\small,
  cell/.style       = {draw, minimum width=6mm, minimum height=4mm, inner sep=0pt},
  header/.style     = {cell, fill=blue!12, font=\small},
  stagelabel/.style = {font=\bfseries, anchor=south},
  cp/.style         = {fill=blue!60!cyan, text=white, rounded corners=2pt,
                       minimum width=50mm, minimum height=7mm, font=\bfseries},
  dflow/.style      = {-{Stealth[length=2.2mm,width=1.8mm]}, thick, blue!70!black},
  cflow/.style      = {-{Stealth[length=2.2mm,width=1.8mm]}, thick, blue!70!black, dashed},
  alab/.style       = {midway, above, font=\footnotesize, align=center},
  blab/.style       = {midway, below, font=\footnotesize, align=center},
]

\def\rowH{0.40}
\def\colW{0.65}
\def\nRows{4}

\def\xS{0}
\def\xT{3.2}
\def\xU{7.85}
\def\xExit{10.65}

\def\yH{0}
\def\yMid{-1.0}
\def\yNoEv{-2.2}
\def\yMatch{-2.7}
\def\yRecirc{-3.2}
\def\yCP{1.55}
\def\yCPlab{1.05}

\node[cp] (cp) at (4.5, \yCP) {Control Plane};

\node[stagelabel] at ({\xS+\colW/2}, {\yH+0.3}) {Stage 0};
\node[header] at ({\xS+0*\colW}, \yH) {$r$};
\node[header] at ({\xS+1*\colW}, \yH) {$t'$};
\foreach \i in {1,...,\nRows} {
  \foreach \k in {0,1} {
    \node[cell] at ({\xS+\k*\colW}, {\yH-\i*\rowH}) {};
  }
}

\node[stagelabel] at ({\xT+2*\colW}, {\yH+0.3}) {Stage 1};
\foreach \lbl [count=\k from 0] in {$f$, $t$, $n$, $d$, $a$} {
  \node[header] at ({\xT+\k*\colW}, \yH) {\lbl};
}
\foreach \i in {1,...,\nRows} {
  \foreach \k in {0,...,4} {
    \node[cell] at ({\xT+\k*\colW}, {\yH-\i*\rowH}) {};
  }
}

\node[stagelabel] at ({\xU+1*\colW}, {\yH+0.3}) {Stage 2};
\foreach \lbl [count=\k from 0] in {$r$, $n_{\text{tot}}$, $n_{\mathcal{P}}$} {
  \node[header] at ({\xU+\k*\colW}, \yH) {\lbl};
}
\foreach \i in {1,...,\nRows} {
  \foreach \k in {0,...,2} {
    \node[cell] at ({\xU+\k*\colW}, {\yH-\i*\rowH}) {};
  }
}

\pgfmathsetmacro{\xSright}{\xS + 1*\colW + 0.3}
\pgfmathsetmacro{\xTleft}{\xT - 0.3}
\pgfmathsetmacro{\xTright}{\xT + 4*\colW + 0.3}
\pgfmathsetmacro{\xUleft}{\xU - 0.3}
\pgfmathsetmacro{\xUright}{\xU + 2*\colW + 0.3}

\draw[dflow] ({\xS-1.5}, \yMid) -- ({\xS-0.3}, \yMid)
  node[alab] {Packet $p$};

\draw[dflow] (\xSright, \yMid) -- (\xTleft, \yMid)
  node[alab] {No\\ match};

\draw[dflow] (\xTright, \yMid) -- (\xUleft, \yMid)
  node[alab] {Eviction:\\ report\\ attached};

\draw[dflow] (\xUright, \yMid) -- (\xExit, \yMid)
  node[alab] {Packet $p$};

\draw[dflow] ({\xS+\colW/2}, {\yH-\nRows*\rowH-0.3})
  -- ({\xS+\colW/2}, \yMatch)
  -- ({\xExit-0.2}, \yMatch)
  -- ({\xExit-0.2}, {\yMid-0.1});
\node[font=\footnotesize, align=center]
  at ({(\xS+\xExit)/2}, {\yMatch-0.22})
  {Match: bypass all stages};

\draw[dflow] ({\xT+2*\colW}, {\yH-\nRows*\rowH-0.3})
  -- ({\xT+2*\colW}, \yNoEv)
  -- ({\xExit-0.5}, \yNoEv)
  -- ({\xExit-0.5}, {\yMid-0.1});
\node[font=\footnotesize, align=center]
  at ({(\xT+\xExit)/2 + 0.5}, {\yNoEv-0.22})
  {No eviction: bypass Stage~2};

\draw[cflow] ({\xU+1*\colW}, {\yH+0.9})
  -- ({\xU+1*\colW}, \yCP)
  -- (cp.east);
\node[font=\footnotesize, align=center, anchor=west]
  at ({\xU+1*\colW+0.15}, \yCPlab)
  {$\mathcal{P}$-heavy prefix\\ reports};

\draw[cflow] (cp.west)
  -- ({\xS+\colW/2}, \yCP)
  -- ({\xS+\colW/2}, {\yH+0.9});
\node[font=\footnotesize, align=center, anchor=east]
  at ({\xS+\colW/2-0.15}, \yCPlab)
  {$\mathcal{P}$-heavy\\ prefixes};

\draw[cflow] ({\xU+1*\colW}, {\yH-\nRows*\rowH-0.3})
  -- ({\xU+1*\colW}, \yRecirc)
  -- ({\xS+1*\colW}, \yRecirc)
  -- ({\xS+1*\colW}, {\yH-\nRows*\rowH-0.3});
\node[font=\footnotesize, align=center]
  at ({(\xS+\xU)/2 + \colW/2}, {\yRecirc-0.22})
  {(Optional) Stage~0 update (e.g., via recirculation)};

\end{tikzpicture}
\caption{Three-stage pipeline. \textbf{Stage~0} is the prefilter table $H'$: each entry stores a $\mathcal{P}$-heavy prefix $r$ and a timestamp $t'$; a packet whose prefix matches $H'$ bypasses the rest of the pipeline. \textbf{Stage~1} is a hash-indexed flow-sampling array (one entry per bucket: flow ID $f$, last-seen time $t$, packet count $n$, property-specific state $d$ and aggregator $a$); on eviction it attaches a flow report to the packet, which then proceeds to Stage~2. \textbf{Stage~2} keeps a per-prefix tally $(r, n_{\text{tot}}, n_{\mathcal{P}})$ and reports a prefix to the control plane once its $\mathcal{P}$-heavy fraction crosses threshold $\beta$. The control plane writes new entries to $H'$; Stage~2 can also update $H'$ via packet recirculation.}
\label{fig:arch}
\end{figure*}

Due to memory constraints, we are unable to monitor all flows in the system, or even all packets of the flows that we do monitor. 
Thus, \sysName introduces two approximations. 

First, for each monitored flow~$f$, we observe only a subsequence~$f' \subseteq f$ 
of its packets. We then compute~$\mathcal{P}(f')$ as an approximation of 
the true score~$\mathcal{P}(f)$ and apply the same threshold $\alpha$ to decide whether $f$ satisfies $\mathcal{P}$. 

Second, for each prefix~$r$, we monitor only a subset of its flows~$r' \subseteq r$, and use this subset to determine whether~$r$ is $\mathcal{P}$-heavy.

To sieve through many flows with limited memory, the table must turn over quickly, so the eviction policy must be largely oblivious to per-flow statistics like size or rate. For example, heavy-hitter-style admission would slow turnover and bias the sample away from smaller flows, where many of the pathologies occur.

To set the stage for later discussions, throughout this paper, we refer to the unit of memory allocated to keep one record as a \emph{bucket}.

Now, rather than one bucket per flow, the main idea is to use one bucket to quickly check over multiple flows in turn.

\label{sec:algo:array}

\subsubsection{Stage 0: Prefilter.}
\label{sec:algo:prefilter}
A small hash-indexed array $H'$ holds prefixes 
that have recently been determined 
to be
\pheavy. When a packet arrives, its prefix $r$ is looked up at the corresponding bucket in $H'$. 
If the bucket is occupied and the stored prefix equals $r$, the packet is filtered out of the measurement pipeline and skips Stages~1 and~2. 
This filtering is only temporary: 
every $H'$ entry has a configurable expiration time, after which $r$ is again processed by Stages~1 and~2 and may be reclassified. 
Thus, a prefix can transition from \pheavy to non-\pheavy (or vice versa); Stage~0 is a cache of recent classifications, not a permanent classification of the prefix.

On a hash collision (a different prefix occupies the bucket), the packet is not filtered and proceeds to Stage~1 as usual; in the worst case we keep measuring an already-decided \pheavy prefix, but we never silently miss one. Entries are removed after a configurable timeout, or manually by the control plane, so that filtered prefixes are eventually re-examined by Stages~1 and~2.

\subsubsection{Stage 1: Flow sampling with an array.} 
\label{sec:algo:array:original}

\sysName uses hash-indexed arrays, where each row in the array corresponds to a bucket, and all buckets behave independently.
To check many prefixes for reordering, we do not want some prefix with a huge number of flows to dominate the data structure.
To this end, we assign flows from the same prefix to the same bucket by hashing prefixes instead of flow IDs, a technique we use in all our algorithms.\footnote{This is not a fundamental restriction: we can also assign multiple buckets to a single prefix, e.g., by treating a /16 prefix as two /17 prefixes in Stage~1 and aggregating their reports in Stage~2. We found the benefits to be limited and did not pursue this direction in the paper.}

Therefore, we fix a bucket $\mathfrak{b}$, and consider the substream of packets hashed to $\mathfrak{b}$.
When a packet $p$ arrives in time $t$ at $\mathfrak{b}$, there are three cases: 

\begin{enumerate}
    \item \textbf{Empty bucket.} 
    If $\mathfrak{b}$ is empty, we always admit the packet, that is, we save in $\mathfrak{b}$, its flow record $\mathit{flow}(p)$, timestamp $t$,  some additional data $d$, the number of packets $n$ of $f$ seen so far (initilized to $0$) and a per-flow aggregator $a$ (usually also initialized to $0$). We note that the additional data $d$ and the aggregator $a$ are specific to the property $\mathcal{P}$ we want to monitor. We discuss three examples in detail in \S~\ref{sec:application}.
\item \textbf{Matching flow.}
    If $flow(p)$'s record is already in $\mathfrak{b}$, we update the record (namely, incrementing the number of packets $n$ by 1, updating the timestamp in memory to $t$, and saving/calculating $d$ and $a$ for the specific property we are monitoring).
    \item \textbf{Hash collision.}
    If $\mathfrak{b}$ is occupied by another flow $\hat{f}$ with record $(\hat{f},\hat{t},\hat{n},\hat{d},\hat{a})$, we check whether $\hat{f}$'s $\mathcal{P}$-value exceeds $\alpha$ (this is typically done using $\hat{a}$ and $\hat{n}$). If it does, we insert $f$ instead (by overwriting $\hat{f}$'s record). Otherwise, we only admit $f$ if $\hat{f}$ has been monitored in memory for a sufficient time ($t-\hat{t}>T$, where $T$ is a timeout threshold\footnote{The timeout $T$ also mitigates cross-connection measurement contamination on 5-tuple reuse: with $T=1$~s, 99.02\% of the (already rare) reuses in our traces are masked, leaving only $\approx 0.01\%$ of 5-tuples that might carry contaminated measurements after a hash collision.}) or for sufficiently many packets ($\hat{n}>C$, where $C$ is a flow size threshold). In any case we report any evicted flow $f'$ by sending $(\mathit{prefix}(\hat{f}),\mathds{1}[\mathcal{P}(\hat{f})\geq\alpha])$ to the next stage.  
\end{enumerate}

Like many data-plane algorithms, \sysName \emph{lazily} expires records on collisions.

Under certain stochastic assumptions on the traffic, we prove that as the total number of packets grows, each prefix is checked at its ``fair share'' rate within its bucket: in proportion to its contribution to the bucket's heavy-flow traffic. See Appendix~\ref{sec:sampling_analysis} for the formal statement and proof.

\subsubsection{Stage~2: Aggregating Prefix Information.}
\label{sec:algo:array:aggregation}

We maintain another hash-indexed array~$H$ 
to keep a tally for each reported prefix~$r$, 
and output~$r$ to the control plane once it is identified as $\mathcal{P}$-heavy. 
Unlike Stage~1, where hash collisions are intentionally exploited to switch between monitored flows, 
Stage~2 aims to \emph{avoid} collisions as much as possible.

Each occupied bucket stores a tuple $(r', n_{\text{tot}}, n_{\mathcal{P}})$, where
$r'$ is the resident prefix,
$n_{\text{tot}}$ is the s
number of flow reports observed and aggregated for~$r'$ in Stage~2, and
$n_{\mathcal{P}}$ is the number of $\mathcal{P}$-heavy flow reports among them.
We fix a minimum-support parameter~$n_{\min}$ to filter out low-confidence cases. 
In addition, we define  $\beta'= \beta-\varepsilon$ to account 
for the estimation error of $\mathcal{P}$ at Stage~1. $0 < \varepsilon < \beta$ is a tunable parameter.

Given an incoming report $X=(r, v)$ for some prefix~$r$, 
where $v\in\{0,1\}$ is the report value, let $\mathfrak{b}=H[h(r)]$ be its corresponding bucket in~$H$.
The following update and replacement rules are applied:
\begin{enumerate}
  \item \textbf{Empty bucket.} If~$\mathfrak{b}$ is empty, admit the report and set 
        $\mathfrak{b}$ to $(r, 1, v)$.
  \item \textbf{Matching prefix.} If~$\mathfrak{b}$ already contains~$r$, increment $n_{\text{tot}}$ by~1 and
        increment $n_{\mathcal{P}}$ by $v$.
        If $n_{\text{tot}}\ge n_{\min}$ and $n_{\mathcal{P}}/n_{\text{tot}}\geq\beta'$, 
        report~$r$ to the control plane and evict the bucket.
  \item \textbf{Hash collision.} If~$\mathfrak{b}$ is occupied by another prefix~$r'$ (a collision), 
        replace~$r'$ with~$r$ only if $v$ is 1; otherwise, drop the report.
        Upon eviction, if the evicted entry satisfies $n_{\mathcal{P}}/n_{\text{tot}}\ge\beta'$
        (even when $n_{\text{tot}}<n_{\min}$), report~$r'$ to the control plane.
\end{enumerate}

Given the reports generated in Stage~1, Stage~2 can only \emph{overestimate} $\mathcal{P}$ for a prefix: 
it may erroneously output a non-$\mathcal{P}$-heavy prefix but will not miss a truly $\mathcal{P}$-heavy one,  
as captured by the following theorem (proof in Appendix~\ref{sec:appendixB}):

\begin{theorem}
\label{thm:no_underestimate}
For each prefix $r$ that is \pheavy according to Stage~1 (namely, the fraction of Stage~1 reports with $v=1$ is at least $\beta$), Stage~2 either reports~$r$ as 
$\mathcal{P}$-heavy or $r$ still resides in bucket~$H[h(r)]$ with 
$n_{\mathcal{P}}/n_{\text{tot}}\ge \beta$.
\end{theorem}

Notice that Theorem~\ref{thm:no_underestimate} implies that some prefixes can remain in~$H$ 
even though they are $\mathcal{P}$-heavy, as there was no trigger to report them.  
To remedy this, the control plane can periodically (or lazily) scan~$H$, 
identify stale buckets using their timestamps, 
report prefixes whose $n_{\mathcal{P}}/n_{\text{tot}}\ge\beta'$, 
and evict these entries from~$H$.

In contrast, overestimation may occur, for example, when multiple non-$\mathcal{P}$-heavy reports for a prefix~$r$ are dropped because its bucket is temporarily occupied by another prefix~$r'$, thereby inflating the observed ratio $n_{\mathcal{P}}/n_{\text{tot}}$ once a $\mathcal{P}$-heavy report for~$r$ arrives; it may also occur when a prefix~$r'$ is reported upon eviction before its statistics have stabilized (i.e., when $n_{\text{tot}}<n_{\min}$), after which additional reports could reduce its ratio below~$\beta$.

The overestimation can be mitigated in two ways:
(i) by appropriately sizing the hash table~$H$ to reduce the number of hash collisions; and
(ii) by evicting stale buckets even when $n_\mathcal{P}<\beta' n_{\text{tot}}$, allowing reports with $v=0$ to be inserted into previously-occupied buckets, thus improving the estimation of $\mathcal{P}(r)$.

\section{Applications}
\label{sec:application}

To instantiate \sysName on a monitoring task, an application has to specify the per-flow property $\mathcal{P}(f)$, its threshold $\alpha$, the prefix-level ratio threshold $\beta$, and the size thresholds $s_f$ and $x$ for non-small flows and non-small prefixes. It also has to spell out the Stage~1 per-flow state: the additional data $d$ kept in each bucket and the aggregator $a$ that tracks $\mathcal{P}(f)$. The remaining parameters of the data plane are not part of the property and are tuned per deployment: the eviction thresholds $T$ and $C$ in Stage~1, the minimum-support $n_{\min}$ in Stage~2, the Stage~0 prefilter timeout, and the array sizes.

We instantiate \sysName on three such properties: path change (\Path, \S\ref{sec:path}), out-of-order delivery (\ooo, \S\ref{sec:reordering}), and jitter (\jitter, \S\ref{sec:jitter}). All three involve TCP flows, and in each case the phenomenon is detectable \emph{only} at the flow level, while we want to find the problematic prefixes. Table~\ref{tab:app-params} summarizes the parameter choices for each application; blank cells are filled in by the corresponding subsection or tuned in \S\ref{sec:eval}.

\subsection{Path Change using TTL (\Path)}
\label{sec:path}

Recall that a flow is identified by its standard five-tuple, and that \sysName observes only one direction of each flow. 
If all packets of $f$ follow the same path from the sender to \sysName, the observed TTL is constant across the flow, except when the sender changes its initial TTL, which is rare. A change in the observed TTL therefore signals a change in this path.
Although the TTL field is also present on UDP packets, we restrict the scope to TCP and exclude QUIC, whose connection migration produces deliberate path changes that would dominate the signal.

\subsubsection{Definitions of path change}

We abstract a packet of $f$ as a tuple $(ID(f), \tau, t)$, where $\tau$ is the observed TTL and $t$ is the timestamp. Sorting packets of $f$ by $t_i$ in ascending order, we say the $i$th packet (with $i \geq 2$) is a \emph{TTL shift} if $\tau_i \neq \tau_{i-1}$. The quantity of interest $\mathcal{P}(f)$ counts the number of such shifts:
\[
\mathcal{P}(f) = \sum_{i=2}^{\sizeof{f}} \mathds{1}[\tau_i \neq \tau_{i-1}].
\]

We use $\alpha = 1$: a flow $f$ is path-changing if $\mathcal{P}(f) \geq 1$, that is, it experienced at least one TTL shift. At the prefix level, $r$ is \pheavy if the fraction of non-small flows in $r$ with $\mathcal{P}(f) \geq 1$ exceeds the threshold $\beta$ from \S\ref{sec:problem}.

\subsubsection{Stage 1 for \Path}

To compute $\mathcal{P}(f)$, Stage~1 stores the TTL of the most recent packet of $f$ as the additional data $d$, and uses the aggregator $a$ to count TTL shifts. When a packet $p$ with TTL $\tau$ arrives, if its record is already in the bucket and $\tau \neq d$, we increment $a$ by one. In either case, we update $d \leftarrow \tau$. The eviction logic and the report to Stage~2 proceed exactly as in \S\ref{sec:algo:array:original}.

\subsubsection{Discussion}

Some forwarding elements rewrite or reset the TTL field along the way. NATs and proxies decrement it like any router and occasionally normalize it to a fixed value; tunneling protocols such as IP-in-IP or GRE may swap inner and outer TTLs at encapsulation or decapsulation. In each of these cases, the observed TTL still reflects the path between the most recent reset point and \sysName, so our signal narrows in scope but remains well-defined. The cases we do exclude are forwarding schemes that split packets of the same five-tuple across multiple paths within a single flow, namely per-packet ECMP and flowlet-based load balancing such as CONGA~\cite{conga}; under either scheme the observed TTL flickers without any real path change. Standard per-flow ECMP~\cite{rfc2992}, the production default, is not affected: every packet of a given five-tuple takes the same path. Multipath transports such as MPTCP fall outside this concern because each subflow has its own five-tuple, and \sysName sees it as a separate flow.

\subsection{Out of order delivery using sequence numbers (\ooo)}
\label{sec:reordering}

Recall that a flow is identified by its standard five-tuple. Reordering can happen for many reasons, most prominently packet loss and the resulting retransmissions, but also route flaps, per-packet load balancing, and queueing variation across parallel paths. \sysName relies on TCP sequence numbers to count out-of-order packets per flow, so the technique applies only to TCP traffic.

\subsubsection{Definitions of reordering}

We abstract a packet of $f$ as a tuple $(ID(f), s, t)$, where $s$ is the TCP sequence number and $t$ is the timestamp. Let $\{(ID(f), s_i, t_i)\}_{i=1}^{\sizeof{f}}$ be the packets of $f$, sorted by $t_i$ in ascending order. We say the $i$-th packet (with $i \geq 2$) is \emph{out-of-order} if $s_i < s_{i-1}$. The property $\mathcal{P}(f)$ is the fraction of out-of-order packets in $f$:
\[
\mathcal{P}(f) = \frac{1}{\sizeof{f}} \sum_{i=2}^{\sizeof{f}} \mathds{1}[s_i < s_{i-1}].
\]

A flow $f$ is reordered if $\mathcal{P}(f) \geq \alpha$ for a threshold $\alpha$. At the prefix level, $r$ is \pheavy if the fraction of non-small flows in $r$ with $\mathcal{P}(f) \geq \alpha$ exceeds the threshold $\beta$ from \S\ref{sec:problem}.

\subsubsection{Stage 1 for \ooo}

To compute $\mathcal{P}(f)$, Stage~1 stores the sequence number of the most recent packet of $f$ as the additional data $d$, and uses the aggregator $a$ to count out-of-order events. When a packet $p$ with sequence number $s$ arrives at the bucket of an already-resident flow, we compare $s$ against $d$: if $s < d$ we increment $a$ by one. In either case, we update $d \leftarrow s$. When $f$ is evicted, we compute $a / (n-1)$ as $\mathcal{P}(f)$ and compare it to $\alpha$. The eviction logic and the report to Stage~2 proceed exactly as in \S\ref{sec:algo:array:original}.

\subsubsection{Discussion}

The condition $s_i < s_{i-1}$ is one of several adjacent-pair tests for out-of-order delivery~\cite{paxson1997end}: counting backward steps ($s_i < s_{i-1}$) and counting forward jumps ($s_i > s_{i-1} + \ell_{i-1}$, where $\ell_{i-1}$ is the payload length in bytes of the preceding packet) detect the same events at opposite sides of the gap, and either choice fits Stage~1's bucket structure. A third definition, $s_i < \max_{j < i} s_j$, fires whenever a packet's sequence number is below the running maximum rather than just below its predecessor; this counts each packet of an out-of-order burst as a separate event, whereas the adjacent-pair tests count one event per burst. All three are implementable in Stage~1 with a single-number $d$, and the choice affects how the count scales with burst size rather than the per-flow memory footprint.

\subsection{Jitter using interarrival times and TCP's TSval (\jitter)}
\label{sec:jitter}

Jitter is the most challenging of our three applications. TCP senders alternate between two regimes: bursts of packets sent within a single sender clock cycle, and gaps that cross a clock boundary.

\sysName uses TSval to distinguish the two regimes. The TSval field is a sender-generated timestamp that increments by one every clock cycle, and is included in TCP packets when the TCP timestamp option is enabled, which holds for approximately 88.9\% of servers in a recent Tranco top-million scan~\cite{vanderlinden2026timestamps}.  Different senders may have clock resolution that are vastly different, such as $10^3$, $10^6$, or $10^9$ ticks per second, and even a single sender may have different clock increments across flows. By using TSval, we can account for these differences and capture the jitter that is introduced by the network rather than the sender's pacing.

In the first regime, \emph{within burst}, the TSval value does not change between packets, implying that their inter-arrival times are large enough compared to the sender's clock increment. Then, it suffices to use the variation in inter-arrival times as a measure for how jittery a flow is.

In practice, TSval differences vary widely: on the CAIDA trace (\S\ref{sec:eval:datasets}) roughly {72\%} of consecutive-packet pairs have no TSval difference (the \emph{within-burst} regime), about {15\%} have a TSval difference in $[1,128]$, another roughly {9\%} in $[129,1024]$, and the remaining roughly {4\%} form a long tail of TSval differences that stretches up to {$2^{30}$} (the largest values are likely 32-bit TSval wrap-arounds rather than genuine clock gaps).
Without accounting for that, the variation in inter-arrival times may be dominated by the pauses on the sender's side between transmitting consecutive packets in the same flow, rather than the fluctuations introduced by changes in network conditions.

The second regime, \emph{between bursts}, captures packets with a nonzero TSval difference. Suppose that each packet spends the same amount of time in transit, then the ratio between consecutive packet interarrival time and TSval difference would roughly be a constant (which is roughly the sender's clock increment). In this case, to capture the network jitter, we consider flows with a large variation of this ratio. 

As a single flow $f$ can switch between these two regimes multiple times, tracking them requires a more complex definition of $\mathcal{P}(f)$, as well as more complex per-flow state in Stage~1. Thus, with a slight abuse of notation, the per-flow fields of Table~\ref{tab:app-params} become tuples in this application rather than scalars (as they were, for example, for \Path).

\subsubsection{Definitions}

A packet from flow $f$ can be abstracted as a $3$-tuple $(ID(f), v, t)$, with $ID(f)$ being its flow ID, $v$ the sender's timestamp value (TSval), and $t$ the timestamp.
In this case, $ID(f)$ is a $4$-tuple of source and destination IP addresses, and source and destination TCP port numbers.

Recall that we assume $t$ is strictly increasing within a flow (Section~\ref{sec:framework}). We also assume $v$ is non-decreasing, which is required by RFC 7323 for PAWS~\cite{rfc7323} and is generally the case in real-world traffic traces~\cite{vanderlinden2026timestamps}.

Let $\{(ID(f), v_i, t_i)\}_{i=0}^{\sizeof{f}-1}$ be the set of packets corresponding to some flow $f$, sorted by time $t_i$ in ascending order.
For $j \in \{1,\ldots,\sizeof{f}-1\}$, the $j$-th inter-arrival time in $f$ is defined as $\Delta t_j = t_j - t_{j-1}$, and the $j$-th 
TSval difference is $\Delta v_j = v_j - v_{j-1}$.

For each flow $f$, we partition its inter-arrival times according to whether the corresponding TSval difference is zero (namely, if we are in \emph{within burst} or \emph{between bursts} regime). 
Namely, let 
$J_0 = \{j \in \{1,\ldots,\sizeof{f}-1\} \mid \Delta v_j = 0 \text{ and } \Delta v_{j-1} = 0 \}$ and
$J_1 = \{j \in \{1,\ldots,\sizeof{f}-1\} \mid \Delta v_j \neq 0 \text{ and } \Delta v_{j-1} \neq 0 \}$. 
If both $|J_0|\geq 2$ and $|J_1|\geq 2$,
$\mathcal{P}(f)$ is then defined as a pair corresponding to the average variation in inter-arrival times in $J_0$ and
the average variation in $\frac{\Delta t_j}{\Delta v_j}$ in $J_1$:
\begin{equation}
\mathcal{P}(f) = \left(\;\frac{1}{\sizeof{J_0}} \sum_{k \in J_0} \sizeof{\Delta t_{k} - \Delta t_{k-1}\vphantom{\frac{\Delta t_{k}}{\Delta v_{k}}}},\; \frac{1}{\sizeof{J_1}} \sum_{k \in J_1} \sizeof{\frac{\Delta t_{k}}{\Delta v_{k}} - \frac{\Delta t_{k-1}}{\Delta v_{k-1}}}\;\right).
\end{equation}
When either $|J_0|<2$ or $|J_1|<2$, we set the corresponding component(s) of $\mathcal{P}(f)$ to $0$.

We say $f$ is jittery if $\mathcal{P}(f) \succ_\vee \alpha$, where $\alpha = ( \alpha_0, \alpha_1 )$ is a pair-valued threshold and $\succ_\vee$ is the disjunctive comparison: $( x_0, x_1) \succ_\vee ( y_0, y_1 )$ iff $x_0 > y_0$ or $x_1 > y_1$.\footnote{Formally, we can collapse this to the framework's scalar threshold of \S\ref{sec:problem} by replacing $\mathcal{P}(f)$ with $\max(\mathcal{P}(f)_0 - \alpha_0,\; \mathcal{P}(f)_1 - \alpha_1)$ and using the threshold $0$.} 

At the prefix level, $r$ is \pheavy if the fraction of non-small flows in $r$ that are jittery exceeds the threshold $\beta$ from \S\ref{sec:problem}.

\subsubsection{Stage 1 for \jitter}
To compute the two components of $\mathcal{P}(f)$, Stage~1 keeps per-flow state for the most recent packet pair and accumulates variations separately for each regime. Concretely, $d$ is a 4-tuple recording the last timestamp, last TSval, last inter-arrival, and last $\frac{\Delta t}{\Delta v}$. At flow admission, last timestamp and last TSval are set from the admitting packet, while last inter-arrival and last $\frac{\Delta t}{\Delta v}$ are both initialized to $-1$. By convention, the last $\frac{\Delta t}{\Delta v} = 0$ marks a previous $\Delta v$ of zero (unambiguous since $\Delta t > 0$ by the framework assumption), and $-1$ marks the absence of a previous $\Delta v$. The aggregator $a = ( a_0, a_1 )$ tracks the two components of $\mathcal{P}(f)$, and $n = ( n_0, n_1 )$ tracks $\sizeof{J_0}$ and $\sizeof{J_1}$.

When a packet $p$ with timestamp $t$ and TSval $v$ arrives at the bucket of an already-resident flow, we compute $\Delta t$ and $\Delta v$ with respect to the last packet. If $\Delta v = 0$ and last $\frac{\Delta t}{\Delta v} = 0$, we add $\sizeof{\Delta t - \text{last inter-arrival}}$ to $a_0$ and increment $n_0$. If $\Delta v \neq 0$ and last $\frac{\Delta t}{\Delta v} > 0$, we add $\sizeof{\frac{\Delta t}{\Delta v} - \text{last }\frac{\Delta t}{\Delta v}}$ to $a_1$ and increment $n_1$. Any other case (regime change, or the first $\Delta v$ of the flow) skips the aggregator update. We then refresh last timestamp to $t$, last TSval to $v$, last inter-arrival to $\Delta t$, and set last $\frac{\Delta t}{\Delta v}$ to $0$ if $\Delta v = 0$ or to $\frac{\Delta t}{\Delta v}$ otherwise.

When $f$ is evicted, we compute $a_0 / n_0$ and $a_1 / n_1$ to determine whether $f$ is \pheavy. The eviction logic and the report to Stage~2 proceed exactly as in \S\ref{sec:algo:array:original}.
\subsubsection{Discussion}

\sysName measures \emph{one-way} jitter from a single passive vantage point inside the network: it observes one direction of a flow and reports how the inter-arrival times vary at the vantage point. RFC 3393's IP packet delay variation~\cite{rfc3393} defines a related notion using two observation points, one at each end of the path, and takes differences of one-way delays. We have one observation point; we use the sender's TSval to approximate the sender-side timing, and the per-pair quantity $\Delta t / \Delta v$ then behaves like the sender's clock increment plus a network-induced delay difference (normalized by $\Delta v$), so its variation across consecutive pairs tracks network jitter. The setting is also distinct from RTT-based jitter, which an endpoint measures from its own outbound traffic by tracking variation in round-trip times. \sysName's signal is observable passively from inside the network, without endpoint cooperation, as long as the TCP timestamp option is enabled.

\section{Evaluation}
\label{sec:eval}

We first evaluate \sysName using a Python simulator on real-world traffic traces. \S\ref{sec:eval:datasets} introduces the dataset and the distribution of $\mathcal{P}(f)$ for each of the three applications, which motivates our per-application choices of $\alpha$. \S\ref{sec:eval:perf} measures \sysName's true-positive and false-positive rates as a function of the total memory budget; at each budget we sweep the partition between Stage 1 and Stage 2 and report the Pareto envelope. The Stage 1 / Stage 2 split chosen for the 1\,MB default budget, together with the other default parameters, is summarized in Table~\ref{tab:app-params}. The simulator lets us sweep memory budgets and parameters cheaply; \S\ref{sec:implementation} validates that the same algorithm meets data-plane resource budgets and throughput targets.

\begin{table}[t]
    \centering
    \small
    \vspace{-0.5em}
    \caption{Default parameter choices across the three \sysName applications.
    For all applications, our default value of $T$ is 1 second, $C$ is 16, $n_{\min}$ is $2^{20}$, and the prefilter
    entries never expire. Small flows and small prefixes thresholds are $s_f=16$ and $x=2$. The number of Stage 1 and
    Stage 2 buckets reflects 1 MB total memory size.}
    \label{tab:app-params}
    \begin{tabular}{|l|c|c|c|}
    \hline
    Parameter & \Path & \ooo & \jitter \\
    \hline

    $\alpha$          &       $1$        &       $2^{-4}$    &     $\alpha_0 = 2^{-5}$s, $\alpha_1 = 2^{-9}$s/cycle  \\
    $\beta'$          &       $2^{-7}$   &       $2^{-2}$      &     $2^{-6}$ \\

    Stage 1 buckets & $32{,}768$ & $16{,}384$ & $16{,}384$ \\
    Stage 2 buckets & $43{,}690$ & $69{,}176$ & $345{,}588$ \\
    \hline
    \end{tabular}
    \vspace{-1em}
    \end{table}

\subsection{Datasets}
\label{sec:eval:datasets}

This section presents several traffic traits that drive our algorithm design.
For all of our measurement and evaluation, we make use of $10$ minutes of the CAIDA Anonymized Internet Traces from 2019 (\texttt{equinix-nyc.dirB.20190117-132000} to \texttt{132900})~\cite{caida19}.
We preprocess the trace to only contain TCP flows from servers (with source port numbers less than 1024) to clients (with destination port numbers at least 1024), with the rationale that these senders are more likely to generate continuous streams of traffic. We additionally require packets to have TSval\,$>0$, as required for \jitter. After preprocessing, the trace contains $41{,}571{,}753$ packets across $1{,}184{,}404$ flows and $10{,}752$ distinct /24 prefixes, with per-prefix flow counts ranging from $1$ to $456{,}391$ (mean $110$, median $3$). Recall that we focus on \emph{non-small} flows and prefixes. By the default parameters set in Table~\ref{tab:app-params}, $137{,}751$ flows and $7{,}551$ prefixes are non-small.

\subsubsection{$\mathcal{P}(f)$ distributions}
\label{sec:eval:ground_truth}

Recall that a flow $f$ is $\mathcal{P}$-heavy if $\mathcal{P}(f) \geq \alpha$.
Due to hardware constraints, $\alpha$ is restricted to powers of $2$.
For some applications, choosing a suitable $\alpha$ is straightforward. 
As TTL shifts are rare in real-world traces, for detecting path changes, a flow $f$ is considered $\mathcal{P}$-heavy if $\mathcal{P}(f)$, its number of TTL shifts, is at least $\alpha = 1$.
For within-burst jitter, applications such as video conferencing and online gaming typically require a variation in delays below $30$ms to avoid noticeable degradation in user experience~\cite{itug1051}. 
We therefore set $\alpha_0 = 2^{-5}$s = $31.25$ms.
For between-burst jitter, $\alpha_1$ is set to $2^{-9}$s/cycle, so that the fraction of flows that exceeds $\alpha_0$ and $\alpha_1$ are comparable.
For \ooo there is no natural threshold; we set $\alpha = 2^{-4}$ because it leaves enough $\mathcal{P}$-heavy flows for the prefix-level evaluation while remaining well above the per-flow reordering rate of typical TCP traffic measured in prior studies~\cite{paxson1997end}.

\begin{figure}
\centering
\begin{subfigure}[t]{0.242\textwidth}
\centering
\includegraphics[width=\textwidth]{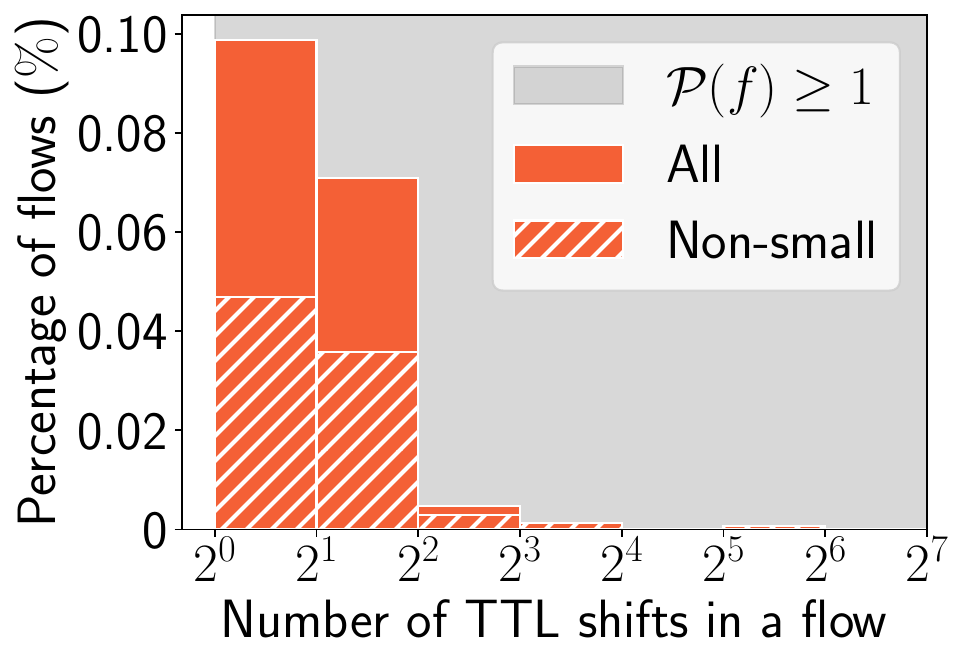}
\caption{\Path}
\label{fig:P_flow:TTL_hist}
\end{subfigure}
\hfill
\begin{subfigure}[t]{0.242\textwidth}
\centering
\includegraphics[width=\textwidth]{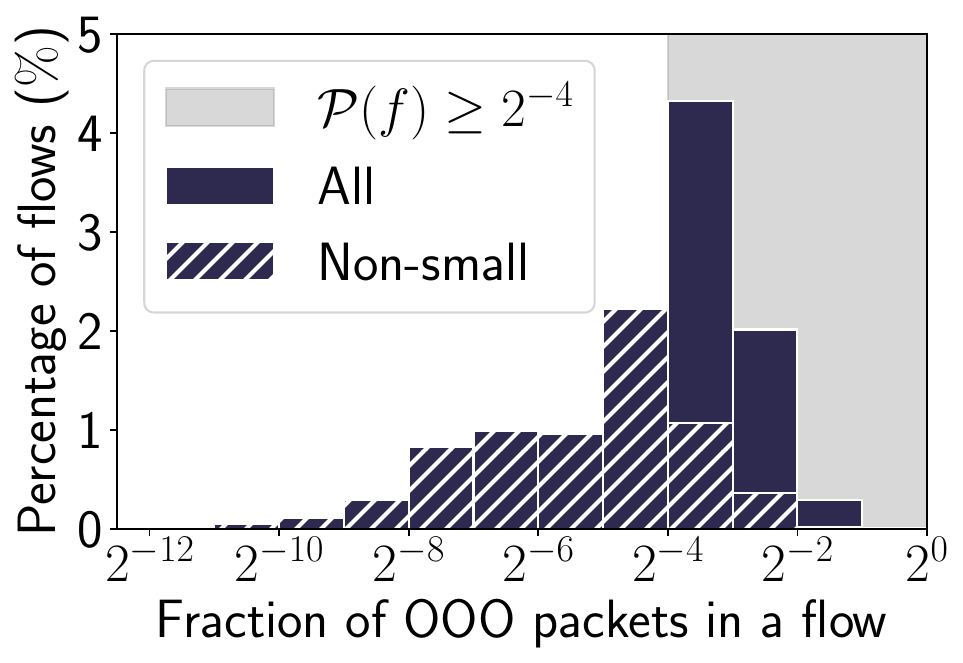}
\caption{\ooo}
\label{fig:P_flow:OOO_hist}
\end{subfigure}
\hfill
\begin{subfigure}[t]{0.242\textwidth}
\centering
\includegraphics[width=\textwidth]{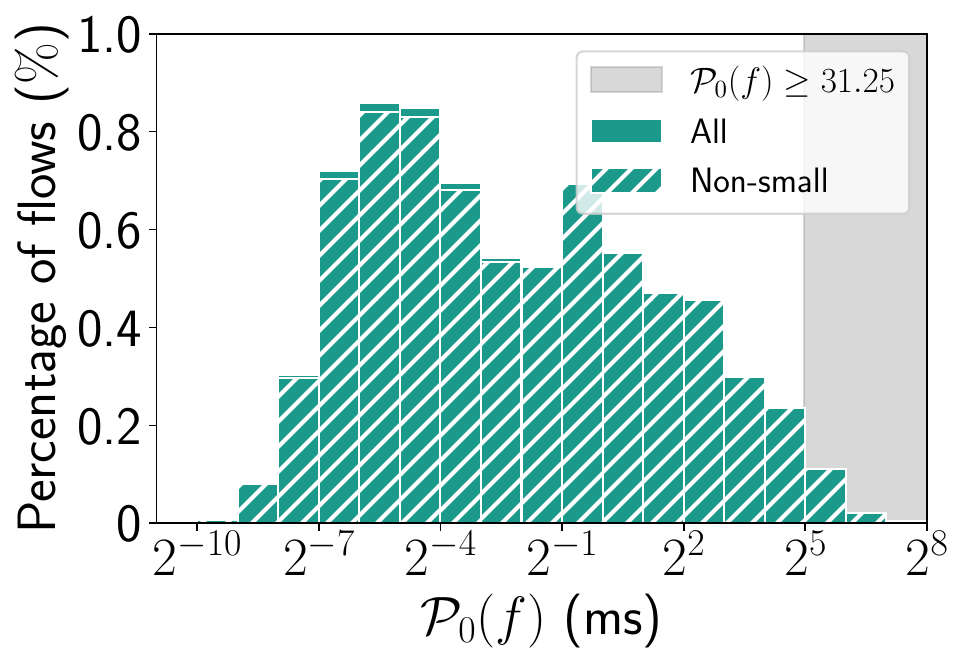}
\caption{\jitter $\mathcal{P}_0$}
\label{fig:P_flow:J0_hist}
\end{subfigure}
\hfill
\begin{subfigure}[t]{0.242\textwidth}
\centering
\includegraphics[width=\textwidth]{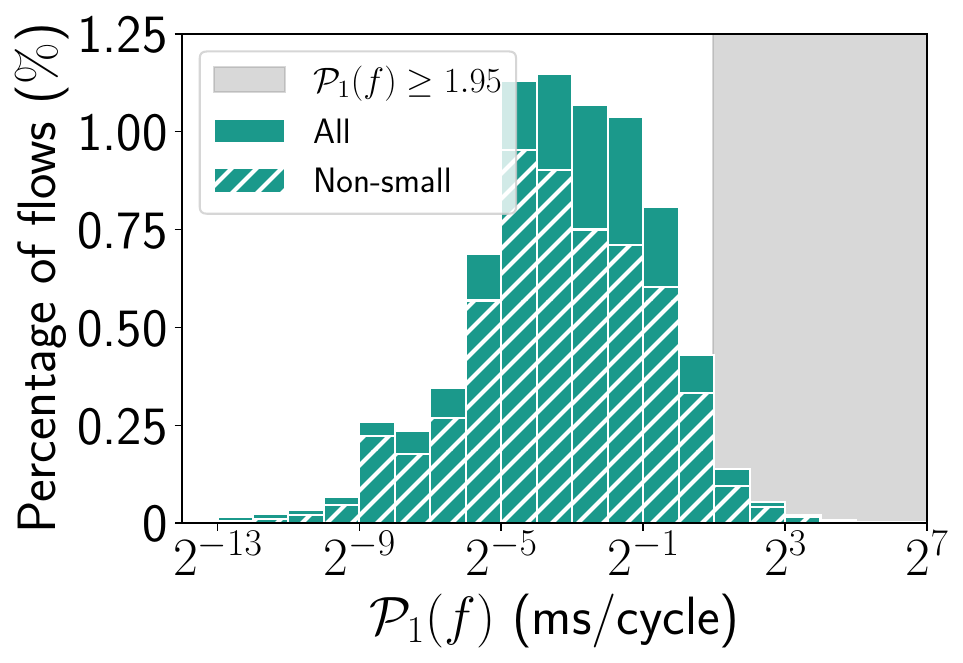}
\caption{\jitter $\mathcal{P}_1$}
\label{fig:P_flow:J1_hist}
\end{subfigure}
\caption{The distribution of flows by $\mathcal{P}(f)$ for each application. Distributions of all flows are shown in solid colors; hatched bars indicate the distribution of non-small flows; the gray-shaded region corresponds to $\mathcal{P}(f) \geq \alpha$. (a) More than $99.82\%$ of flows experience no TTL shift; we show the distribution over the remaining flows. (b) $12.12\%$ of flows experience packet reordering; the distribution is truncated to flows with $\mathcal{P}(f) \geq 2^{-12}$. (c, d) $7.44\%$ ($7.53\%$) of flows have positive $\mathcal{P}_0$ ($\mathcal{P}_1$); $54$ ($207$) such flows from the upper and lower tails are omitted for better visualization.}
\label{fig:P_flow}
\end{figure}

For each application, Fig.~\ref{fig:P_flow} presents the distribution of flows with respect to $\mathcal{P}(f)$.
Recall that only non-small $\mathcal{P}$-heavy flows are relevant for identifying $\mathcal{P}$-heavy prefixes.
While $\mathcal{P}$-heavy flows are already rare in each application, non-small $\mathcal{P}$-heavy flows are rarer still, comprising only $0.09\%$ of flows for \Path, $1.46\%$ for \ooo, and $0.29\%$ for \jitter.
This highlights the needle-in-the-haystack challenge inherent in our problem.

\subsubsection{Flow-to-prefix correlation}
\label{sec:eval:correlation}

A pre-condition for \sysName to work is that per-flow values of $\mathcal{P}$ within a prefix carry information about the prefix as a whole. We quantify this with the Pearson correlation coefficient (PCC) between $\mathcal{P}(f)$ and the per-prefix average computed from the \emph{other} flows in that prefix. We compute two leave-one-out variants: a \emph{pair-weighted} mean (each adjacent packet pair counts equally, so longer flows carry more weight) and a \emph{flow-mean} (each flow counts equally regardless of its length).

\begin{table}[b!]
\centering
\small
\caption{Pearson correlation between per-flow $\mathcal{P}(f)$ and the leave-one-out /24-prefix value. $\mathrm{pair}$ weights each adjacent packet pair equally; $\mathrm{flow}$ weights each flow equally. Non-small thresholds ($s_f, x$) are taken from Table~\ref{tab:app-params}.}
\label{tab:flow-prefix-correlation}
\begin{tabular}{lcccc}
\toprule
& \multicolumn{2}{c}{All flows \& prefixes} & \multicolumn{2}{c}{\shortstack{Non-small \\ flows \& prefixes}} \\
\cmidrule(lr){2-3} \cmidrule(lr){4-5}
Property & $\mathrm{pair}$ & $\mathrm{flow}$ & $\mathrm{pair}$ & $\mathrm{flow}$ \\
\midrule
\jitter $\mathcal{P}_0$ (within-burst)  & 0.19 & 0.20 & 0.21 & 0.24 \\
\jitter $\mathcal{P}_1$ (between-burst) & 0.71 & 0.72 & 0.34 & 0.55 \\
\ooo                                    & 0.29 & 0.36 & 0.39 & 0.46 \\
\Path                                   & 0.64 & 0.68 & 0.87 & 0.87 \\
\bottomrule
\end{tabular}
\end{table}

We compute PCC for each application separately. Table~\ref{tab:flow-prefix-correlation} reports values for both \emph{all} flows and prefixes and only \emph{non-small} flows and prefixes, after processing the full input window. All values are \emph{positive}, confirming that per-flow signal is informative about the prefix in each case. However, the correlation strength varies between applications; this hints at how aggressively we can set $\beta$: a higher PCC means fewer sampled flows are needed to recover a confident prefix-level estimate. PCC is a precondition, not a predictor: it captures only \emph{linear} correlation, while \sysName ultimately makes threshold decisions.

\subsection{\sysName Performance}
\label{sec:eval:perf}

\begin{figure*}[t]
\begin{minipage}[t]{0.66\textwidth}
  \centering
  \includegraphics[width=\textwidth]{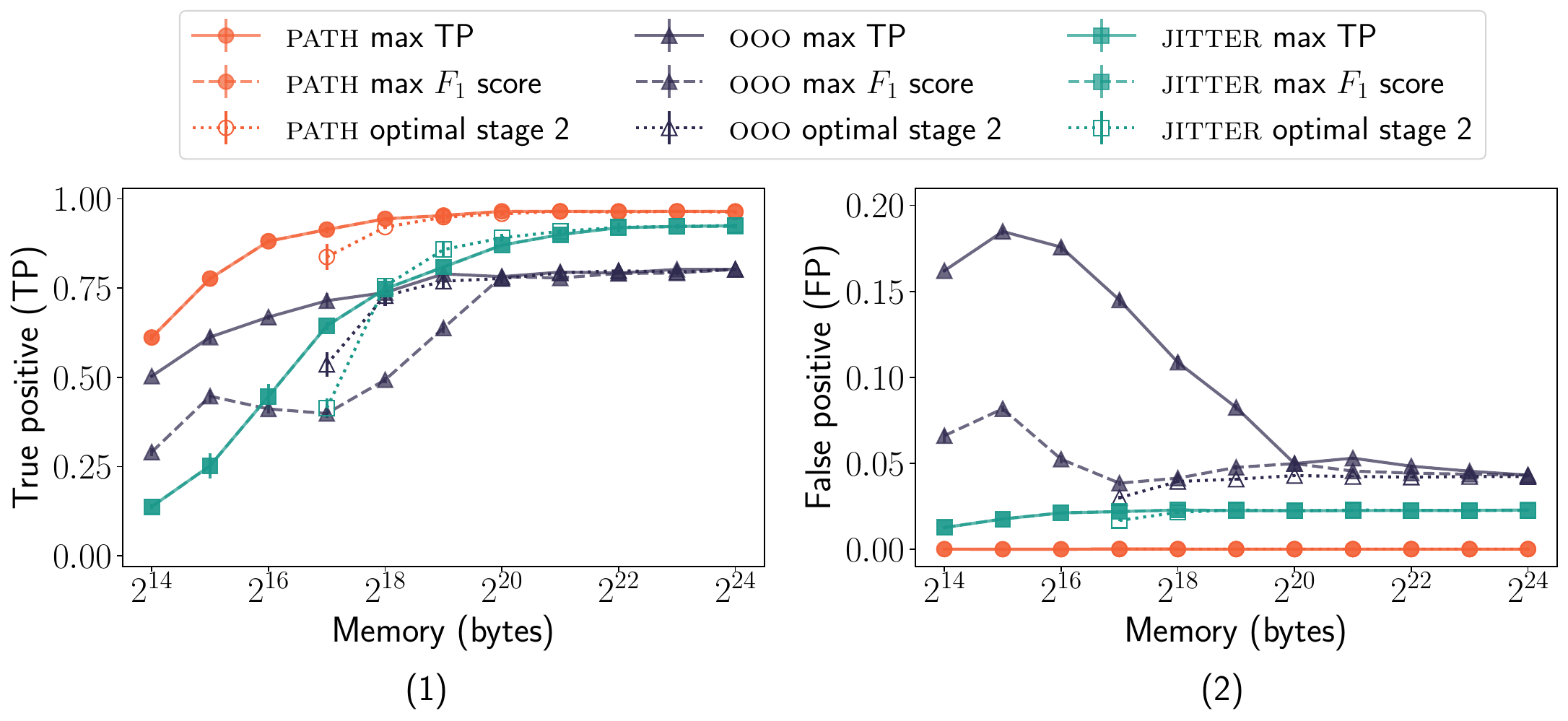}
  \vspace{-1.5em}
  \caption{Pareto envelope on the sizes between Stage 1 and Stage 2,\\ maximizing different metrics.}
  \label{fig:performance}
\end{minipage}\hfill
\begin{minipage}[t]{0.33\textwidth}
  \centering
  \includegraphics[width=\textwidth]{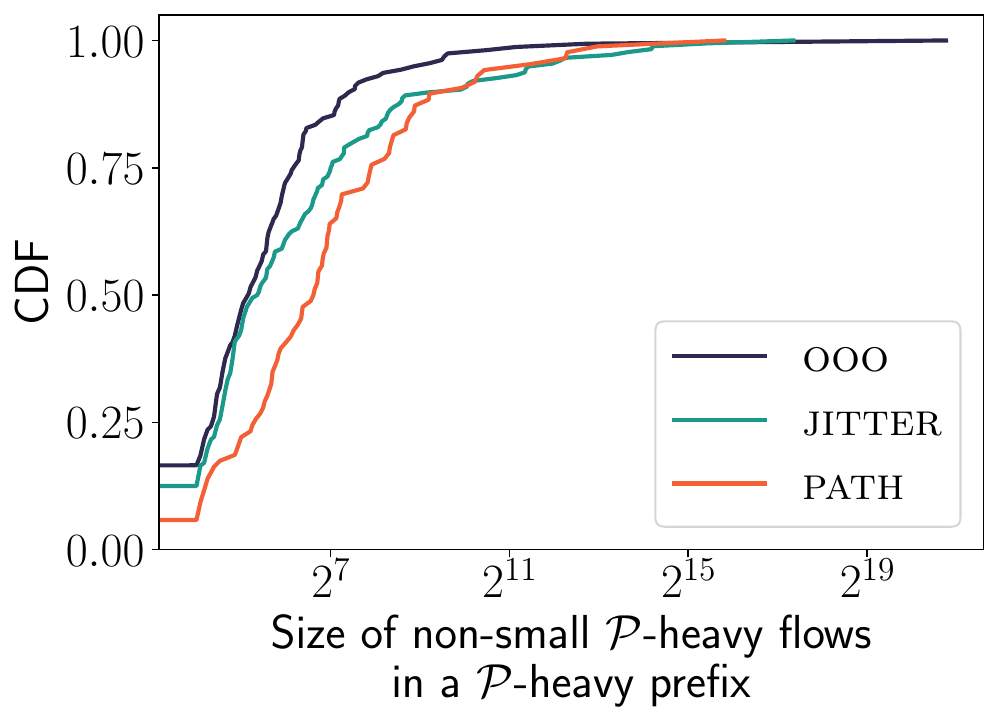}
  \vspace{-1.5em}
  \caption{CDF of the total size of all non-small $\mathcal{P}$-heavy flows in a $\mathcal{P}$-heavy prefix.}
  \label{fig:discrep}
\end{minipage}
\vspace{-0.5em}
\end{figure*}

Figure~\ref{fig:performance} shows the true-positive (TP) rate (left) and false-positive (FP) rate (right) of \sysName as a function of the total memory available to Stages 1 and 2 combined, for each of the three applications. Each point is the \emph{best} configuration we could find at that memory budget: we swept every partition of the budget between the memory footprint of Stage 1 and of Stage 2, and kept the one that maximized the metric of interest (this is the ``Pareto envelope'' label on each curve). We plot two such envelopes per application, one maximizing TP and one maximizing the $F_1$ score. For reference, we also include a third curve per application, the \emph{optimal Stage 2} baseline: an idealized Stage 2 implemented as a list that holds every prefix without collisions (not implementable in the data plane, but useful as an upper bound on what Stage 2 contributes when it is not the bottleneck). The gap between the two realizable envelopes and this idealized line shows how much accuracy is lost to Stage 2's hash collisions at each memory budget. 

 At a 1 MB ($2^{20}$-byte) budget, the partition that maximizes TP coincides with the one that maximizes $F_1$ for all three applications. We sweep partitions under the restriction that Stage 1's bucket count is a power of two, so Stage 1 takes $w \cdot 2^k$ bytes (where $w$ is the per-bucket width) and Stage 2 takes the rest. The chosen partitions are: \Path $0.62$ MB Stage 1 ($2^{15}$ buckets $\times$ $20$ B) and $0.38$ MB Stage 2; \ooo $0.41$ MB Stage 1 ($2^{14}$ buckets $\times$ $26$ B) and $0.59$ MB Stage 2; \jitter $0.70$ MB Stage 1 ($2^{14}$ buckets $\times$ $45$ B) and $0.30$ MB Stage 2. Stage 2 is identical across applications, so the partition is driven by Stage 1's per-flow width: \Path's $20$ bytes per flow lets Stage 1 afford $2^{15}$ buckets and still 
  leave nearly $40\%$ of the budget for Stage 2, while \jitter's $45$  bytes per flow caps Stage 1 at $2^{14}$ buckets and consumes most of the budget. \ooo sits between the two. 

  With this memory partition,  Stage 1 covers $99.1$--$99.5\%$ of all /24 prefixes (a prefix is \emph{covered} if at least one of its flows is tracked in Stage 1), and $16.6$--$16.9\%$ of all flows, with the ranges spanning the three applications. Interestingly, if we focus only on \emph{non-small} \pheavy flows, \jitter covers $72.68\%$ of its \pheavy flows, \Path covers $61.86\%$, and \ooo only $45.35\%$. This partially explains the gap in true positives between \jitter and \ooo. Note that coverage percentage only indicates if a flow was checked by \sysName at least once. Some \pheavy flows may be covered, but \sysName may still miss their pathological events.

Also note that, when given at least $0.25$ MB of total memory, \sysName achieves the best performance for \Path in terms of both TP and FP, across both Pareto envelopes and the baseline.
In contrast, \sysName achieves the worst performance for \ooo.
This discrepancy may be attributed to differences in the distribution of the aggregate size (total number of packets) of non-small \pheavy flows among \pheavy prefixes.
For a given prefix, suppose the anomalies appear uniformly at random during the time its flow is being monitored in Stage 1, then the larger the aggregate size, the easier it is for \sysName to catch it.
This is in fact an indirect implication of Lemma~\ref{lem}.
This intuition is also confirmed by Fig.~\ref{fig:discrep}, which shows that the aggregate size of non-small \pheavy flows in each \pheavy prefix tends to be the largest for \Path, followed by \jitter and then \ooo.

\paragraph{Per-stage funneling.}
\begin{table}[t]
\centering
\small
\renewcommand{\arraystretch}{1.1}
\caption{Funneling ratio between consecutive stages across four 5\,M-packet CAIDA chunks. For \Path, Stage~2 to control-core funneling is N/A because not enough \pheavy prefixes were found.}
\label{tab:funneling}
\begin{tabular}{|l|c|c|}
\hline
App & S\,1\,$\to$\,S\,2 & S\,2\,$\to$\,Control \\
\hline
\Path   & 117 & N/A \\
\ooo    & 110 & 3.4K \\
\jitter & 106 & 651 \\
\hline
\end{tabular}
\end{table}
Table~\ref{tab:funneling} shows the reduction (in the number of inputs) each stage achieves on four 5\,M-packet server-to-client TCP-filtered CAIDA chunks, with \sysName's parameters taken from Table~\ref{tab:app-params}. We have obtained the funneling ratio over 13 configurations of Stage~1 and Stage~2 worker counts. Stage~1\,$\to$\,Stage~2 ranges between $98$--$133$ with mean $111$ across all configurations, while Stage~2\,$\to$\,controller ranges between $515$--$6300$ with a mean of $1895$. We note that Stage~1\,$\to$\,Stage~2 funneling is almost identical across applications, while Stage~2\,$\to$\,controller funneling depends on the application as the number of \pheavy prefixes varies greatly across applications.

\section{Implementation}
\label{sec:implementation}

We have built two \sysName prototypes that, together, exercise the two dominant execution models of programmable data planes. The first (\S\ref{sec:p4_implementation}) is a \emph{pipeline-model} P4/Lucid implementation on a Tofino switch: every packet traverses a fixed sequence of match-action-unit (MAU) stages, and the binding constraint is per-stage memory access. The second (\S\ref{sec:dpu_implementation}) is a \emph{run-to-completion} implementation on the NVIDIA BlueField-3 SmartNIC: each ARM core processes a packet end-to-end before starting the next one, with the SmartNIC's hardware pipeline acceleration as a co-design; here per-packet CPU cycles and load balancing across the cores are what matter. The two implementations let us characterise \sysName at the two extremes of the design space while running the same Stage~0/1/2 architecture.

\subsection{P4/Lucid implementation}
\label{sec:p4_implementation}

We have implemented a P4 prototype of \sysName, for the \Path and \ooo applications, on a Tofino switch using $192$-$194$ lines of code in Lucid~\cite{sonchack2021lucid}.

Essentially, each column of the Stage~1 bucket in Figure~\ref{fig:arch} (the 4-tuple flow ID $f$, the timestamp $t$ and the packet count $n$, the property-specific state $d$, and the aggregator $a$) is realized as its own per-prefix register array. A separate ``used'' flag array tells the data plane whether the bucket is occupied, so the empty-vs-match-vs-collision dispatch of \S\ref{sec:algo:array:original} reduces to a small match on (used, flow ID) computed in parallel across the column arrays.

A single packet pass through the Tofino pipeline can either evict and report the resident flow or install the incoming flow into the bucket, but not both, because the per-column register arrays are touched once per pass. We use packet recirculation to do both: the original pass emits the Stage~1$\to$Stage~2 report on eviction, and the recirculated copy writes the new 5-tuple into the bucket. The recirculation rate is therefore one per Stage~1 eviction, which is the Stage~1$\to$Stage~2 funneling ratio (Table~\ref{tab:funneling}); empirically this is on the order of one recirculation per $\sim 110$ packets.

Having these recirculations anyway, we take the opportunity to fold the Stage~2 processing of the eviction report into the same recirculation pass that installs the new flow. Because the two touch disjoint global state (Stage~2's per-prefix arrays on one side, Stage~1's per-flow column arrays on the other), we run them within a single recirculation. This halves the number of pipeline stages Lucid reports for the data plane, without increasing other resources. For both the \Path and the \ooo application, with $M=2^{16}$ Stage~1 buckets and $M_2=2^{15}$ Stage~2 buckets (and correspondingly $16$- and $15$-bit hashes), the resulting P4 program compiles (with Intel's \texttt{bf-p4c} on the Lucid-generated P4) to $10$ MAU stages on ingress and $2$ on egress, using $40$ TCAM blocks, $199$ SRAM blocks, $564$ hash bits, $9$ SALU units, $38$ VLIW instructions, and $154$--$156$ PHV bytes.

The footprint fits even on Tofino~1: all stages, except for one in which the Hash Distribution Unit is fully utilized by the per-flow and per-prefix hashes, are lightly used (under $50\%$ on every other resource), leaving room for additional functionality.

One challange in the implementation is that Tofino's stateful arithmetic units cannot divide (or other floating point operations), so comparing averages with a threshold is not directly realizable in the data plane. For the \Path and \ooo applications, we circumvent this, by maintaing a variable that represents $a'=a/\alpha-n$ (or, $a/\beta-n$ for Stage~2), which is incremented by $1/\alpha-1$ when $a$ should be incremented, and decrement by 1 when it should not. Threshold comparison then reduces to comparing $a'$ with 0.

Notice that the \jitter application, and in particular inter-burst jitter calculation, is more challenging as it requires a division per packet, that can only be approximated by a combination of a lookup table and an arithmetic shift. We do not provide a P4/Lucid implementation for \jitter; \jitter implementation in SmartNIC is presented in \S\ref{sec:dpu_implementation}.

\subsection{SmartNIC Implementation}
\label{sec:dpu_implementation}

\begin{figure*}[t]
\centering
\begin{tikzpicture}[
  >={Stealth[length=2mm]},
  font=\footnotesize,
  hwbox/.style = {draw, fill=white, rounded corners=2pt, minimum height=6mm,
                  minimum width=11mm, align=center, inner sep=2pt, font=\scriptsize},
  swbox/.style = {draw, fill=white, rounded corners=2pt, minimum height=6mm,
                  minimum width=11mm, align=center, inner sep=2pt, font=\scriptsize},
  ring/.style  = {draw, fill=white, ellipse, minimum width=10mm,
                  minimum height=4.5mm, font=\scriptsize, inner sep=1pt, align=center},
  ctrl/.style  = {draw, fill=white, rounded corners=2pt, minimum height=6mm,
                  minimum width=11mm, align=center, font=\scriptsize},
  flow/.style  = {-{Stealth[length=2mm]}, thick},
  alab/.style  = {font=\scriptsize, align=center},
]

\node[hwbox] (s0)   at (0.2, 2.5) {Stage 0\\prefiltering};
\node[hwbox] (hash) at (1.675, 2.5) {HW hash\\stored in\\metadata};
\node[hwbox] (rss)  at (3.15, 2.5) {RSS by\\hash\\value};

\draw[flow] (s0)   -- (hash);
\draw[flow] (hash) -- (rss);

\node[ring]  (q0)   at (4.625, 3.5) {DPDK\\Q$_0$};
\node[ring]  (q1)   at (4.625, 2.5) {DPDK\\Q$_1$};
\node               at (4.625, 2.0) {$\vdots$};
\node[ring]  (qn)   at (4.625, 1.5) {DPDK\\Q$_n$};

\draw[flow] (rss.north east) .. controls (3.9, 3.5) and (3.9, 3.5) .. (q0.west);
\draw[flow] (rss.east) -- (q1.west);
\draw[flow] (rss.south east) .. controls (3.9, 1.5) and (3.9, 1.5) .. (qn.west);

\node[swbox] (w10)  at (6.1, 3.5) {Stage\,1\\Worker};
\node[swbox] (w11)  at (6.1, 2.5) {Stage\,1\\Worker};
\node               at (6.1, 2.0) {$\vdots$};
\node[swbox] (w1n)  at (6.1, 1.5) {Stage\,1\\Worker};

\draw[flow] (q0) -- (w10);
\draw[flow] (q1) -- (w11);
\draw[flow] (qn) -- (w1n);

\node[ring]  (rep0) at (7.575, 3.0) {pkt ring};
\node               at (7.575, 2.65) {$\vdots$};
\node[ring]  (rep1) at (7.575, 2.0) {pkt ring};

\draw[flow] (w10.east) -- (rep0.west);
\draw[flow] (w11.east) -- (rep0.west);
\draw[flow] (w1n.east) -- (rep1.west);

\node[swbox] (w20)  at (9.05, 3.0) {Stage\,2\\Worker};
\node               at (9.05, 2.65) {$\vdots$};
\node[swbox] (w21)  at (9.05, 2.0) {Stage\,2\\Worker};

\draw[flow] (rep0) -- (w20);
\draw[flow] (rep1) -- (w21) node[alab, midway, below=6pt] {reports};

\node[ring]  (verd) at (10.525, 2.5) {verdict\\ring};
\node[ctrl]  (ctrl) at (12, 2.5) {Control\\core};

\draw[flow] (w20.east) -- (verd.west);
\draw[flow] (w21.east) -- (verd.west);
\draw[flow] (verd) -- (ctrl)
  node[alab, midway, below=6pt] {\pheavy\\prefix\\reports};

\begin{scope}[on background layer]
  \coordinate (htop)  at (4.625, 4.0);
  \coordinate (hbot)  at (4.625, 0.4);
  \coordinate (swtop) at (9.05,  4.0);
  \coordinate (swbot) at (9.05,  0.4);
  \node[fit=(s0)(rss)(q0)(qn)(htop)(hbot), inner sep=6pt,
        draw, fill=blue!8, rounded corners=3pt] (hwbg) {};
  \node[fit=(w10)(w1n)(rep0)(rep1)(w20)(w21)(verd)(ctrl)(swtop)(swbot),
        inner sep=6pt,
        draw, fill=yellow!12, rounded corners=3pt] (swbg) {};
\end{scope}

\node[anchor=south, font=\scriptsize\bfseries, align=center]
  at (hwbg.north) {ASAP$^2$ pipeline (hardware)};
\node[anchor=south, font=\scriptsize\bfseries, align=center]
  at (swbg.north) {ARM cores (DPDK, software)};

\draw[flow] (ctrl.south) -- ++(0, -1.21) -| ($(s0.south)+(6pt,0)$)
  node[alab, pos=0.25, below=1pt, xshift=-8pt] {add entry to HW};

\node[ring] (pin)  at (-0.05, -0.2) {pkt\_in};
\node[ring] (pout) at (12.05, -0.2) {pkt\_out};
\draw[flow] (pin.east) -- (pout.west);

\draw[flow] (pin) -- (pin |- s0.south)
  node[alab, midway, below=8pt, xshift=7pt+1em] {packet\\mirroring};

\end{tikzpicture}
\caption{BlueField-3 implementation of \sysName.
The ASAP$^2$ hardware pipeline (blue) tap-mirrors each packet and
RSS-dispatches it to one of the ARM worker cores (yellow). The
control core, the main coordination thread of the DPDK application,
installs Stage~0 prefilter entries for prefixes Stage~2 declares
\pheavy.}
\label{fig:dpu_arch}
\end{figure*}
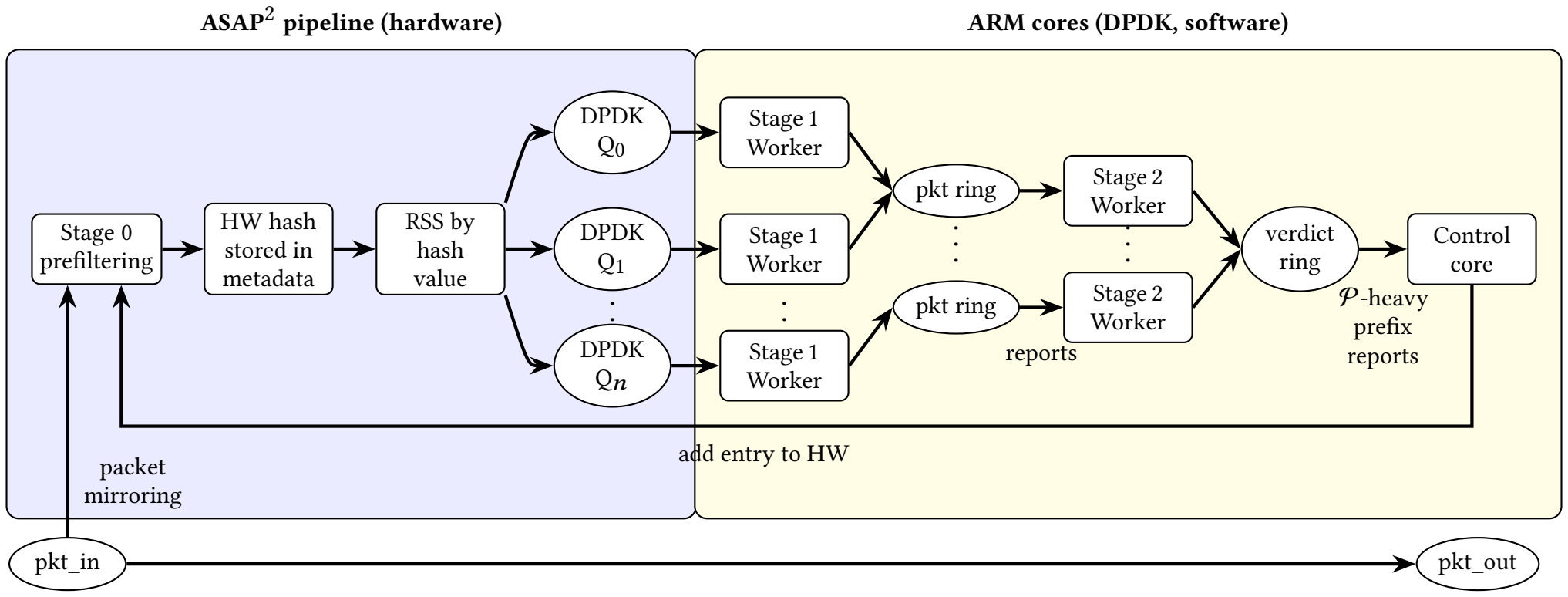

We have implemented \sysName on the NVIDIA BlueField-3~\cite{nvidiaBF3}, a high-performance SmartNIC that integrates programmable hardware with general-purpose processing (Figure~\ref{fig:dpu_arch}). We envision the BlueField-3 deployed as an in-line virtual network function (VNF): every packet on the monitored link traverses the SmartNIC and is forwarded back out unmodified, with a mirrored copy delivered to the \sysName pipeline.

In our deployment, the BlueField-3 has two 100\,Gbps Ethernet ports and combines two processing domains: 16 ARM Cortex-A78AE cores for software processing and an Accelerated Switching and Packet Processing (ASAP$^2$), which is a programmable hardware pipeline based on the disaggregated Reconfigurable Match Tables (dRMT) model~\cite{chole2017drmt}. The hardware pipeline supports fast, stateless operations (e.g., exact match, field copy, hash computation, and forwarding) but lacks the general-purpose registers (as in P4) needed to maintain the per-flow sampling table and per-prefix aggregator at the heart of \sysName.

To address this, we adopt a hybrid design. The hardware pipeline performs prefix masking, hashing, and dispatch: it masks each packet to its monitored prefix, hashes the prefix bits into packet metadata, and uses RSS on the metadata field to deliver every packet of a given prefix to the same ARM worker. Thus, we effectively shard the monitored prefix space across the cores. 

We allocate each Stage~1 sampling table as a per-core array of fixed-size buckets in DDR-resident memory, with no shared writers and no synchronization: a single load fetches the candidate bucket, a 5-tuple flow-id compare decides hit-versus-miss, and the per-application update runs to completion.  Stages~1 and~2 communicate reports through (multiple-producers, single-consumer) DPDK~\cite{dpdk} rings, where Stage~2 follows the same per-core sharded layout, with each Stage~2 worker draining its own ring and writing to its own aggregator table.  The control core is also the main thread of the DPDK application: it brings up the workers and the ASAP$^2$ pipeline at startup and tears them down at exit. DOCA Flow~\cite{nvidia_doca_flow} API calls are issued only by the control core; the data-plane workers never modify hardware state.

\subsubsection{Performance}
\label{sec:dpu_performance}

\paragraph{Balancing between Stage~1 cores.}
Because \sysName shards the monitored prefix space across the Stage~1 workers, throughput is bounded by the slowest worker, which is the worker that receives the most packets.

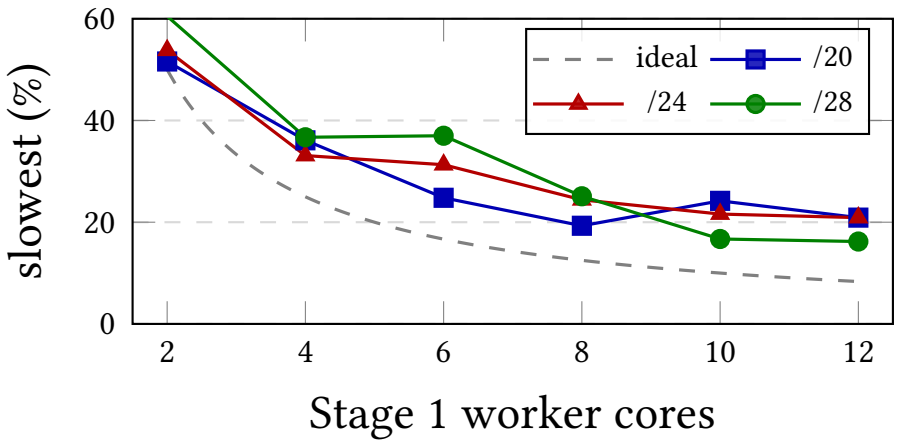
\begin{figure}[t]
\centering
\begin{tikzpicture}
\begin{axis}[
    width=0.78\columnwidth,
    height=3.6cm,
    xlabel={Stage~1 worker cores},
    ylabel={slowest (\%)},
    xmin=1.5, xmax=12.5,
    ymin=0, ymax=60,
    xtick={2,4,6,8,10,12},
    ytick={0,20,40,60},
    ymajorgrids=true,
    grid style={dashed,gray!30},
    legend pos=north east,
    legend style={font=\scriptsize, fill=white, fill opacity=0.85, draw opacity=1, text opacity=1, inner sep=1pt, row sep=-1pt},
    legend columns=2,
    label style={font=\footnotesize},
    tick label style={font=\scriptsize},
    xlabel near ticks,
    ylabel near ticks,
    every axis plot/.append style={line width=0.6pt, mark size=1.6pt},
]

\addplot+[domain=2:12, samples=80, smooth, no marks, dashed, gray, line width=0.6pt]
        {100/x};
\addlegendentry{ideal}

\addplot+[mark=square*, mark options={fill=blue!70!black}, color=blue!70!black]
    coordinates {
        (2, 51.6) (4, 36.1) (6, 24.8) (8, 19.3) (10, 24.2) (12, 20.9)
    };
\addlegendentry{/20}

\addplot+[mark=triangle*, mark options={fill=red!70!black}, color=red!70!black]
    coordinates {
        (2, 53.8) (4, 33.1) (6, 31.3) (8, 24.4) (10, 21.6) (12, 20.9)
    };
\addlegendentry{/24}

\addplot+[mark=*, mark options={fill=green!50!black}, color=green!50!black]
    coordinates {
        (2, 60.5) (4, 36.7) (6, 37.0) (8, 25.1) (10, 16.7) (12, 16.2)
    };
\addlegendentry{/28}
\end{axis}
\end{tikzpicture}
\caption{Load balance across Stage~1 worker cores, averaged across four 5\,M-packet chunks of the server-to-client TCP filtered CAIDA 2019 trace (Section~\ref{sec:eval}). Each curve plots the slowest worker's share of received traffic against the number of workers, for source-side prefix lengths \mbox{/20}, \mbox{/24}, and \mbox{/28}; the dashed reference is the ideal $1/N$ share.
Notice that hash-based RSS in DOCA Flow is inherently imbalanced when the number of cores is not a power of two.}
\label{fig:loadbalance}
\end{figure}

Figure~\ref{fig:loadbalance} reports the slowest worker's share of the received traffic. Adding workers reduces the slowest core's share, as expected, but the curves flatten well above the $1/N$ ideal: at 12 cores the slowest core still handles 16--21\% of traffic, roughly twice its fair share. The cause is intrinsic to the workload, not to the dispatch: a handful of prefixes account for a disproportionate volume of bytes in any backbone trace, and prefix-hash dispatch cannot break those prefixes apart without giving up the per-prefix locality that \sysName depends on (thus, different prefix granularities have the same behavior).

\paragraph{Per-stage packet/report processing time.}
We measured the time it takes to process a packet or a report by instrumenting each worker with the ARM architectural counter and report ranges across four 5\,M-packet server-to-client TCP-filtered CAIDA chunks (Section~\ref{sec:eval}), with 8 Stage 1 workers and one Stage 2 worker (below we explain why this operating point is chosen; other configurations yield very similar results).  Table~\ref{tab:cycles} summarizes the per-stage cost. Stage~1 takes $\sim 155\,$ns per packet for \Path and \ooo, and $\sim 160\,$ns for \jitter (recall that \jitter requires a floating-point operation, to measure jitter between bursts).

Stage~2 takes $\sim 420$--$650\,$ns per report (mainly due to ineffective prefetching). As packets/reports are processed serially in a run-to-completion manner, a single Stage~1 worker processes between $\sim 6.3\,$Mpps (\jitter) and $\sim 6.4\,$Mpps (\Path, \ooo).

The aggregate throughput at $N$ Stage~1 workers is bounded by the slowest worker rather than by $N \cdot 6.3\,$Mpps, because prefix-hash dispatch concentrates traffic on a few workers (Figure~\ref{fig:loadbalance}). At $N=8$ with the /24 aggregation we use throughout the paper, the slowest worker carries $\sim 24\%$ of traffic, giving an aggregate of $6.3 / 0.24 \approx 26\,$Mpps. At a 600-byte average backbone packet size (a conservative estimate, below the $\sim 800$\,B mean we observe across CAIDA's 100\,Gbps trace summaries~\cite{caida100g}), this is $\sim 125\,$Gbps of CPU-side capacity, above the 100\,Gbps line rate that the deployment has to sustain: at realistic packet sizes the link saturates first, and provisioning more than 8 Stage~1 workers does not add throughput. This count is also a lower bound on the wire-side rate, because the Stage~0 prefilter drops \pheavy traffic at hardware before it reaches Stage~1; the sustainable wire rate is therefore at least the above. Only at adversarial small-packet workloads (e.g., 64-byte frames, which need $\sim 150\,$Mpps to fill 100\,Gbps) does Stage~1's per-flow update become the limit, and the ARM cores cannot close that gap.

\begin{table}[t]
\centering
\small
\renewcommand{\arraystretch}{1.1}
\caption{Per-stage processing time across four 5\,M-packet CAIDA chunks with $8$ Stage~1 and $1$ Stage~2 worker. For \Path, Stage~0 update time is N/A because not enough \pheavy prefixes were found.}
\label{tab:cycles}
\begin{tabular}{|l|c|c|c|}
\hline
App & S\,1 (ns/pkt) & S\,2 (ns/rep) & S\,0 updates ($\mu$s) \\
\hline
\Path   & 154--156 & 414--419 & N/A \\
\ooo    & 155--156 & 429--885 & 1.8--2.1 \\
\jitter & 158--160 & 442--822 & 2.0--2.6 \\
\hline
\end{tabular}
\end{table}

A single Stage~2 worker keeps pace with up to $110 \cdot 160/540 \approx 32$ Stage~1 workers, more than the number of cores available on the BlueField-3. Stage~0 entry installation is more expensive ($\sim 1.8$--$2.6\,\mu$s per call, dominated by hardware commit inside), but it runs on the control core and fires only $8$--$74$ times per chunk, so it does not affect data-plane throughput.

As a cross-check, we re-measured the per-stage funneling ratio (\S\ref{sec:eval:perf}) on the SmartNIC across 13 configurations of Stage~1 and Stage~2 worker counts and obtained essentially the same values, confirming that worker-count partitioning does not change the algorithm-level funneling.

Once Stage~2 has declared a prefix \pheavy, Stage~0 drops its traffic in hardware before it ever reaches Stage~1. Across the four chunks, with 8 Stage~1 and a single Stage~2 worker, the share of offered traffic that gets prefiltered this way is consistently under $0.5\%$ for all applications. The one exception is a single chunk where Stage~2 declared a particularly large prefix \pheavy for \jitter, pushing the prefiltered share to $\sim 9\%$. Throughput numbers in the rest of this section refer to the post-Stage-0 rate offered to the software pipeline.

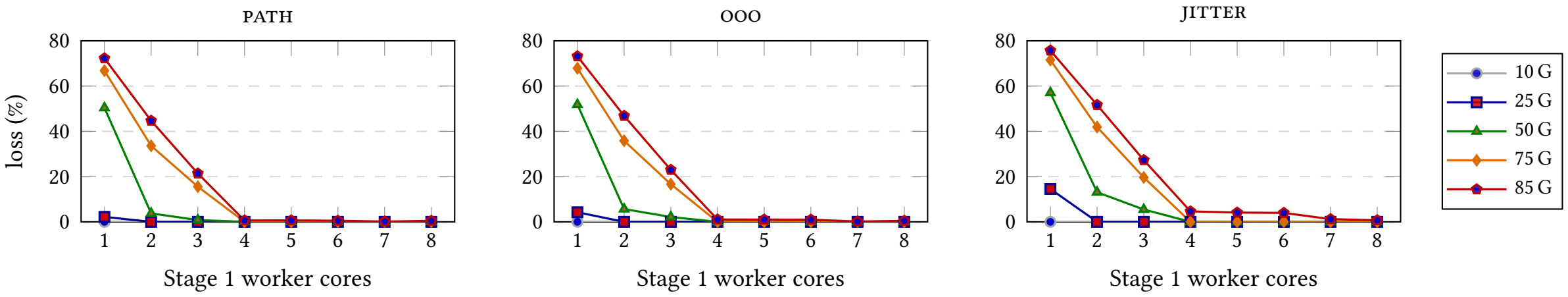
\begin{figure*}[t]
\centering
\begin{tikzpicture}
\begin{groupplot}[
    group style={
        group size=3 by 1,
        horizontal sep=1.0cm,
        ylabels at=edge left,
    },
    width=0.30\textwidth,
    height=3.4cm,
    xlabel={Stage~1 worker cores},
    ylabel={loss (\%)},
    xmin=0.5, xmax=8.5,
    ymin=0, ymax=80,
    xtick={1,2,3,4,5,6,7,8},
    ytick={0,20,40,60,80},
    ymajorgrids=true,
    grid style={dashed,gray!30},
    label style={font=\footnotesize},
    tick label style={font=\scriptsize},
    title style={font=\footnotesize, yshift=-1ex},
    legend style={font=\scriptsize, fill=white, fill opacity=0.85, draw opacity=1,
                  text opacity=1, inner sep=1pt, row sep=-1pt},
    legend columns=1,
    every axis plot/.append style={line width=0.6pt, mark size=1.4pt},
]

\nextgroupplot[title={\Path}, legend to name=lossleg]
\addplot+[mark=*,         color=gray!70]            coordinates {
    (1,0.00)(2,0.00)(3,0.00)(4,0.00)(5,0.00)(6,0.00)(7,0.00)(8,0.00)};
\addlegendentry{10\,G}
\addplot+[mark=square*,   color=blue!60!black]      coordinates {
    (1,2.19)(2,0.00)(3,0.00)(4,0.00)(5,0.00)(6,0.00)(7,0.00)(8,0.00)};
\addlegendentry{25\,G}
\addplot+[mark=triangle*, color=green!50!black]     coordinates {
    (1,50.37)(2,3.73)(3,0.81)(4,0.00)(5,0.00)(6,0.00)(7,0.00)(8,0.00)};
\addlegendentry{50\,G}
\addplot+[mark=diamond*,  color=orange!85!black]    coordinates {
    (1,66.80)(2,33.60)(3,15.54)(4,0.00)(5,0.00)(6,0.00)(7,0.00)(8,0.00)};
\addlegendentry{75\,G}
\addplot+[mark=pentagon*, color=red!75!black]       coordinates {
    (1,72.27)(2,44.69)(3,21.38)(4,0.63)(5,0.64)(6,0.50)(7,0.12)(8,0.46)};
\addlegendentry{85\,G}

\nextgroupplot[title={\ooo}, ylabel={}]
\addplot+[mark=*,         color=gray!70]            coordinates {
    (1,0.00)(2,0.00)(3,0.00)(4,0.00)(5,0.00)(6,0.00)(7,0.00)(8,0.00)};
\addplot+[mark=square*,   color=blue!60!black]      coordinates {
    (1,4.23)(2,0.00)(3,0.00)(4,0.00)(5,0.00)(6,0.00)(7,0.00)(8,0.00)};
\addplot+[mark=triangle*, color=green!50!black]     coordinates {
    (1,51.81)(2,5.65)(3,2.15)(4,0.00)(5,0.00)(6,0.00)(7,0.00)(8,0.00)};
\addplot+[mark=diamond*,  color=orange!85!black]    coordinates {
    (1,67.87)(2,35.82)(3,16.65)(4,0.00)(5,0.00)(6,0.00)(7,0.00)(8,0.00)};
\addplot+[mark=pentagon*, color=red!75!black]       coordinates {
    (1,73.17)(2,46.84)(3,22.98)(4,1.04)(5,1.00)(6,0.97)(7,0.13)(8,0.46)};

\nextgroupplot[title={\jitter}, ylabel={}]
\addplot+[mark=*,         color=gray!70]            coordinates {
    (1,0.00)(2,0.00)(3,0.00)(4,0.00)(5,0.00)(6,0.00)(7,0.00)(8,0.00)};
\addplot+[mark=square*,   color=blue!60!black]      coordinates {
    (1,14.51)(2,0.00)(3,0.00)(4,0.00)(5,0.00)(6,0.00)(7,0.00)(8,0.00)};
\addplot+[mark=triangle*, color=green!50!black]     coordinates {
    (1,57.04)(2,13.08)(3,5.46)(4,0.00)(5,0.00)(6,0.00)(7,0.00)(8,0.00)};
\addplot+[mark=diamond*,  color=orange!85!black]    coordinates {
    (1,71.51)(2,41.90)(3,19.62)(4,0.00)(5,0.00)(6,0.00)(7,0.00)(8,0.00)};
\addplot+[mark=pentagon*, color=red!75!black]       coordinates {
    (1,75.71)(2,51.67)(3,27.29)(4,4.62)(5,4.10)(6,3.96)(7,1.20)(8,0.70)};
\end{groupplot}

\node[anchor=west] at ([xshift=3mm]group c3r1.east) {\pgfplotslegendfromname{lossleg}};
\end{tikzpicture}
\vspace{-1.5em}
\caption{Stage~1 packet loss vs.\ worker cores at five offered rates, replaying a 200\,K-packet CAIDA chunk (367\,B mean; Stage~0 disabled).}
\label{fig:throughput-loss}
\vspace{-0.5em}
\end{figure*}

\paragraph{Throughput Measurements}
We have conducted end-to-end throughput measurements on the BlueField-3 to validate the above performance analysis and to characterise \sysName's real Stage~1 throughput under a $200$K-packet CAIDA chunk (with padded payload to fit each packet's size) replayed continuously from a separate host.

The results are shown in Figure~\ref{fig:throughput-loss}. In particular, for each application, the figure plots the packet loss rate against the offered load for different numbers of Stage~1 workers, with a single Stage~2 worker and different offered rates (up to 85 Gbps, which is the maximum line rate in our deployment). To isolate Stage~1's performance, in these experiments, no entries are installed in the Stage~0 prefilter (namely, every packet that arrives at smartNIC goes to Stage~1 and is processed in software).

Stage 1's saturation point is visible as a sharp transition from near-zero loss to a non-negligible loss floor as the number of workers decreases below a certain threshold.  At $10\,$Gbps a single worker suffices; $2$ for $25\,$Gbps, $4$ for $50\,$Gbps, $8$ for $85\,$Gbps. Notice that at high offered loads, even with enough Stage~1 workers, there is still a residual loss (less than $1\%$) due to the imbalance across workers discussed above.

Interestingly, we observe that a single Stage~1 worker \emph{on its own} sustains roughly $7.8\,$Mpps for \Path and \ooo and $6.8\,$Mpps for \jitter. This is higher than the $\sim 6.4\,$Mpps per-core ceiling derived from the cycle measurement in Table~\ref{tab:cycles} (taken under 8-worker contention), because a single core does not contend with others. Moreover, our $200$K-packet trace replayed continuously keeps the per-flow bucket array and the heaviest /24 buckets resident in L2 across the entire run (a real, non-repeating backbone traffic would not produce such a hit rate). As the number of Stage 1 workers grows, the per-core capacity we measure approaches the cycle prediction.

Across applications, \Path and \ooo are indistinguishable; \jitter needs $1$--$2$ extra cores to sustain $85\,$Gbps (attributable to the larger per-flow state and a floating-point divide for $J_1$). The single Stage~2 sees no loss, and so is not a bottleneck.

\section{Related work}
\label{sec:related}

This section discusses prior work related to the \sysName framework itself; the applications we instantiate on it have their own measurement literatures, which we do not survey here.

Compact data structures and streaming algorithms for in-network telemetry are an active research area, driven by the gap between the queries operators want and the limited memory and per-packet compute available on programmable switches and SmartNICs. A recent survey~\cite{landau2025compact} reviews this body of work in depth; below we focus on the strands that contrast most directly with how \sysName turns flow-level state into prefix-level reports.

\vspace{-0.7em}
\paragraph{Data-plane efficient data structures for volume-based metrics.}
For heavy-hitter queries, HashPipe~\cite{sivaraman2017heavy} adapts SpaceSaving~\cite{metwally2005efficient} to work with the data-plane constraints, using a multi-stage hash-indexes array.
PRECISION~\cite{basat2020designing} further incorporates the idea of Randomized Admission Policy~\cite{basat2019randomized} to better deal with the massive number of small flows generally found in network traffic.
While such heavy-hitter data structures can be extended to maintain the per-flow state required for tracking performance metrics, doing so would inevitably require a large amount of memory when the analysis is not restricted to heavy flows.

\vspace{-0.7em}
\paragraph{Data-plane efficient data structures for performance metrics.}
Several systems detect performance metrics in the data plane.
Marple is a general-purpose network telemetry platform with a database-like query language~\cite{narayana2017language}.
While Marple can analyze out-of-order packets, the compiler generates a data-plane implementation that requires per-flow state.
$\Delta$-sketch~\cite{feibish2022flow} detects packet loss in one switch by comparing two sketches that sit on the ingress and egress pipelines respectively.
Several solutions for measuring round-trip delay in the data plane~\cite{P4RTT,zheng2022unbiased,sengupta2022continuous} have a similar flavor to identifying \pheavy prefixes, as in both cases keeping at least some state is necessary, with the difference that for $\mathcal{P}$-heaviness we generally need to match more than a pair of packets.
The algorithm proposed by Liu et al.~~\cite{liu2020memory} for detecting flows with a large number of out-of-order packets remains the work most related to ours.
Liu et al.~\cite{liu2020memory} works around the memory lower bound by assuming out-of-order packets always arrive within some fixed period of time.
In contrast, we circumvent the lower bound using the more natural observation that $\mathcal{P}$-heaviness is correlated among flows within a prefix, and identify \pheavy prefixes instead of flows.
Finally, the idea of detecting anomalies through measuring at different levels of granularities is explored in Sonata~\cite{gupta2018sonata}.
While Sonata starts at a coarser level of granularity and narrows down the search, \sysName directly measures at the finer flow level, and infer the metric of interest at the coarser prefix level.

\section{Conclusion}

\sysName turns within-flow pathologies into prefix-level signals without keeping per-flow state for every flow. On the CAIDA backbone trace it catches $78\%$--$96\%$ of problematic prefixes at false-positive rates under $5\%$ in less than $1$\,MB, and the same design fits in $10$ Tofino ingress stages and sustains $\sim 29$\,Mpps on $10$ ARM cores of a BlueField-3. The three applications we instantiated are starting cases: Stage~1's per-flow state suffices for bursty packet loss, runaway retransmissions, and duplicate-ACK bursts on the data side, and for ACK-side signals like the ECN-echo rate or the number of SACK blocks the receiver routinely lists, each requiring only a new $\mathcal{P}(f)$ while the rest of the pipeline carries over. Bidirectional vantage support is also feasible within the same architecture. Finally, the $\alpha$ and $\beta$ thresholds were picked offline; the controller could nudge them based on the prefix mix Stage~2 actually sees, so that \sysName follows shifting workloads without manual retuning.

\bibliographystyle{ACM-Reference-Format}
\bibliography{refs}

@article{paxson1997end,
  title={End-to-end {Internet} packet dynamics},
  author={Paxson, Vern},
  journal={IEEE/ACM Transactions on Networking},
  volume = {7},
  number = {3},
  month = {June},
  pages={277--292},
  year={1997}
}

@misc{rfc2992,
  author       = {C. Hopps},
  title        = {Analysis of an Equal-Cost Multi-Path Algorithm},
  howpublished = {RFC 2992, IETF},
  month        = {November},
  year         = {2000}
}

@inproceedings{conga,
  title     = {{CONGA}: Distributed Congestion-Aware Load Balancing for Datacenters},
  author    = {Alizadeh, Mohammad and Edsall, Tom and Dharmapurikar, Sarang and Vaidyanathan, Ramanan and Chu, Kevin and Fingerhut, Andy and Lam, Vinh The and Matus, Francis and Pan, Rong and Yadav, Navindra and Varghese, George},
  booktitle = {Proceedings of the 2014 ACM SIGCOMM Conference},
  year      = {2014},
  pages     = {503--514}
}

@misc{rfc3393,
  author       = {C. Demichelis and P. Chimento},
  title        = {{IP} Packet Delay Variation Metric for {IP} Performance Metrics ({IPPM})},
  howpublished = {RFC 3393, IETF},
  month        = {November},
  year         = {2002}
}

@inproceedings{vanderlinden2026timestamps,
  author    = {Vik Vanderlinden and Tom Van Goethem and Mathy Vanhoef},
  title     = {Time and Time Again: Leveraging {TCP} Timestamps to Improve Remote Timing Attacks},
  booktitle = {Network and Distributed System Security Symposium (NDSS)},
  year      = {2026},
  month     = {February},
  publisher = {Internet Society}
}

@misc{rfc7323,
  author       = {D. Borman and R. Braden and V. Jacobson and R. Scheffenegger},
  title        = {{TCP} Extensions for High Performance},
  howpublished = {RFC 7323, IETF},
  month        = {September},
  year         = {2014}
}

@inproceedings{liu2020lean,
  author    = {Zaoxing Liu and Samson Zhou and Ori Rottenstreich and Vladimir Braverman and Jennifer Rexford},
  title     = {Memory-efficient performance monitoring on programmable switches with lean algorithms},
  booktitle = {Symposium on Algorithmic Principles of Computer Systems (APOCS)},
  year      = {2020},
  pages     = {31--44},
  publisher = {SIAM}
}

@inproceedings{pint2020,
  author    = {Ran Ben Basat and Sivaramakrishnan Ramanathan and Yuliang Li and Gianni Antichi and Minlan Yu and Michael Mitzenmacher},
  title     = {{PINT}: Probabilistic In-band Network Telemetry},
  booktitle = {Proceedings of the ACM SIGCOMM Conference},
  year      = {2020},
  pages     = {662--680}
}

@misc{rfc3954,
  author       = {B. Claise},
  title        = {Cisco Systems {NetFlow} Services Export Version 9},
  howpublished = {RFC 3954, IETF},
  month        = {October},
  year         = {2004}
}

@misc{phaal2001sflow,
  author       = {P. Phaal and S. Panchen and N. McKee},
  title        = {{InMon} Corporation's {sFlow}: A Method for Monitoring Traffic in Switched and Routed Networks},
  howpublished = {RFC 3176, IETF},
  month        = {September},
  year         = {2001}
}

@misc{caida19,
  author = {CAIDA},
  title = {The {CAIDA UCSD} Anonymized {Internet} Traces 2019 - {January} 17th},
  howpublished = "\url{https://www.caida.org/data/passive/passive_dataset.xml}",
  year = {2019}
}

@inproceedings{gupta2018sonata,
  title={Sonata: Query-driven streaming network telemetry},
  author={Gupta, Arpit and Harrison, Rob and Canini, Marco and Feamster, Nick and Rexford, Jennifer and Willinger, Walter},
  booktitle={Proceedings of the 2018 conference of the ACM special interest group on data communication},
  pages={357--371},
  year={2018}
}

@inproceedings{sivaraman2017heavy,
  title={Heavy-hitter detection entirely in the data plane},
  author={Sivaraman, Vibhaalakshmi and Narayana, Srinivas and Rottenstreich, Ori and Muthukrishnan, Shan and Rexford, Jennifer},
  booktitle={ACM SIGCOMM Symposium on SDN Research},
  pages={164--176},
  year={2017}
}

@inproceedings{metwally2005efficient,
  title={Efficient computation of frequent and top-k elements in data streams},
  author={Metwally, Ahmed and Agrawal, Divyakant and Abbadi, Amr El},
  booktitle={International Conference on Database Theory},
  pages={398--412},
  year={2005},
  organization={Springer}
}

@article{basat2019randomized,
  title={Randomized admission policy for efficient top-k, frequency, and volume estimation},
  author={Basat, Ran Ben and Chen, Xiaoqi and Einziger, Gil and Friedman, Roy and Kassner, Yaron},
  journal={IEEE/ACM Transactions on Networking},
  volume={27},
  number={4},
  pages={1432--1445},
  year={2019},
  publisher={IEEE}
}

@article{basat2020designing,
  title={Designing heavy-hitter detection algorithms for programmable switches},
  author={Basat, Ran Ben and Chen, Xiaoqi and Einziger, Gil and Rottenstreich, Ori},
  journal={IEEE/ACM Transactions on Networking},
  volume={28},
  number={3},
  pages={1172--1185},
  year={2020},
  publisher={IEEE}
}

@inproceedings{liu2020memory,
  title={Memory-efficient performance monitoring on programmable switches with lean algorithms},
  author={Liu, Zaoxing and Zhou, Samson and Rottenstreich, Ori and Braverman, Vladimir and Rexford, Jennifer},
  booktitle={Symposium on Algorithmic Principles of Computer Systems},
  pages={31--44},
  year={2020},
  organization={SIAM}
}

@inproceedings{P4RTT,
  title={Measuring {TCP} round-trip time in the data plane},
  author={Chen, Xiaoqi and Kim, Hyojoon and Aman, Javed M and Chang, Willie and Lee, Mack and Rexford, Jennifer},
  booktitle={ACM SIGCOMM Workshop on Secure Programmable Network Infrastructure},
  pages={35--41},
  year={2020}
}

@inproceedings{zheng2022unbiased,
  title={Unbiased Delay Measurement in the Data Plane},
  author={Zheng, Yufei and Chen, Xiaoqi and Braverman, Mark and Rexford, Jennifer},
  booktitle={Symposium on Algorithmic Principles of Computer Systems (APOCS)},
  pages={15--30},
  year={2022},
  organization={SIAM}
}

@inproceedings{sengupta2022continuous,
  title={Continuous in-network round-trip time monitoring},
  author={Sengupta, Satadal and Kim, Hyojoon and Rexford, Jennifer},
  booktitle={ACM SIGCOMM},
  pages={473--485},
  year={2022}
}

@inproceedings{feibish2022flow,
  title={Flow-level loss detection with $\Delta$-sketches},
  author={Feibish, Shir Landau and Liu, Zaoxing and Ivkin, Nikita and Chen, Xiaoqi and Braverman, Vladimir and Rexford, Jennifer},
  booktitle={ACM SIGCOMM Symposium on SDN Research},
  pages={25--32},
  year={2022}
}

@inproceedings{narayana2017language,
  title={Language-directed hardware design for network performance monitoring},
  author={Narayana, Srinivas and Sivaraman, Anirudh and Nathan, Vikram and Goyal, Prateesh and Arun, Venkat and Alizadeh, Mohammad and Jeyakumar, Vimalkumar and Kim, Changhoon},
  booktitle={ACM SIGCOMM},
  pages={85--98},
  year={2017}
}

@misc{itug1051,
  author       = {{International Telecommunication Union}},
  title        = {Latency measurement and interactivity scoring under real application data traffic patterns},
  series       = {ITU-T Recommendation},
  number       = {G.1051},
  month        = mar,
  year         = {2023},
  url          = {https://handle.itu.int/11.1002/1000/15468}
}

@inproceedings{sonchack2021lucid,
  title={Lucid: A language for control in the data plane},
  author={Sonchack, John and Loehr, Devon and Rexford, Jennifer and Walker, David},
  booktitle={ACM SIGCOMM Conference},
  pages={731--747},
  year={2021}
}

@inproceedings{rmt,
  author    = {Pat Bosshart and Glen Gibb and Hun-Seok Kim and George Varghese and Nick McKeown and Martin Izzard and Fernando Mujica and Mark Horowitz},
  title     = {Forwarding Metamorphosis: Fast Programmable Match-action Processing in Hardware for {SDN}},
  booktitle = {ACM SIGCOMM},
  year      = {2013}
}

@manual{nvidiaBF3,
  author       = {{NVIDIA Corporation}},
  title        = {{NVIDIA BlueField-3 Networking Platform}},
  url          = {https://resources.nvidia.com/en-us-accelerated-networking-resource-library/datasheet-nvidia-bluefield},
  note         = {Accessed: 2025-05-16},
  organization = {NVIDIA Corporation}
}

@inproceedings{chole2017drmt,
  author    = {Sharad Chole and Andy Fingerhut and Sha Ma and Anirudh Sivaraman and Shay Vargaftik and Alon Berger and Gal Mendelson and Mohammad Alizadeh and Shang-Tse Chuang and Isaac Keslassy and Ariel Orda and Tom Edsall},
  title     = {{dRMT}: Disaggregated Programmable Switching},
  booktitle = {ACM SIGCOMM},
  pages     = {1--14},
  year      = {2017},
  doi       = {10.1145/3098822.3098823}
}

@misc{dpdk,
  title        = {Data Plane Development Kit ({DPDK})},
  author       = {{The Linux Foundation}},
  url          = {https://www.dpdk.org},
  note         = {Accessed: 2025-05-16}
}

@manual{nvidia_doca_flow,
  title        = {{NVIDIA DOCA Flow Programming Guide}},
  author       = {{NVIDIA Corporation}},
  year         = {2024},
  url          = {https://docs.nvidia.com/doca/sdk/doca+flow/index.html},
  note         = {Accessed: 2025-05-16},
  organization = {NVIDIA Corporation}
}

@article{janson2018tail,
  author  = {Svante Janson},
  title   = {Tail bounds for sums of geometric and exponential variables},
  journal = {Statistics \& Probability Letters},
  volume  = {135},
  pages   = {1--6},
  year    = {2018}
}

@misc{caida100g,
  title        = {{Trace Statistics for CAIDA Anonymized 100G Internet Traces}},
  author       = {{CAIDA UCSD}},
  year         = {2024--2026},
  url          = {https://www.caida.org/catalog/datasets/100g_trace_stats/},
  note         = {Accessed: 2026-06-06}
}

@article{landau2025compact,
  author    = {Shir {Landau Feibish} and Zaoxing Liu and Jennifer Rexford},
  title     = {Compact Data Structures for Network Telemetry},
  journal   = {ACM Computing Surveys},
  volume    = {57},
  year      = {2025},
  doi       = {10.1145/3716819}
}

@inproceedings{cormode2003finding,
  title={Finding hierarchical heavy hitters in data streams},
  author={Cormode, Graham and Korn, Flip and Muthukrishnan, Shanmugavelayutham and Srivastava, Divesh},
  booktitle={Proceedings 2003 VLDB Conference},
  pages={464--475},
  year={2003},
  organization={Elsevier}
}

@article{manousis2022enabling,
  title={Enabling efficient and general subpopulation analytics in multidimensional data streams},
  author={Manousis, Antonis and Cheng, Zhuo and Basat, Ran Ben and Liu, Zaoxing and Sekar, Vyas},
  journal={arXiv preprint arXiv:2208.04927},
  year={2022}
}

@inproceedings{zhang2004online,
  title={Online identification of hierarchical heavy hitters: algorithms, evaluation, and applications},
  author={Zhang, Yin and Singh, Sumeet and Sen, Subhabrata and Duffield, Nick and Lund, Carsten},
  booktitle={Proceedings of the 4th ACM SIGCOMM Conference on Internet Measurement},
  pages={101--114},
  year={2004}
}

\appendix
\section{Stage~1 Sampling Analysis}
\label{sec:sampling_analysis}
In this section, we analyze the number of times a flow with a certain size is sampled.
Let $S$ denote the stream of packets processed by Stage~1 and $\mathcal{F}$ the set of flows in $S$.

Consider a prefix $r$ when the hash function is fixed.
Let $\mathfrak{b}$ be the bucket prefix $r$ is hashed to, and we know all the flows as well as the prefixes that are hashed to $\mathfrak{b}$.
With a slight abuse of notation, we write $r \in \mathfrak{b}$ when the bucket with index $h(r)$ is $\mathfrak{b}$.
We also write $f \in \mathfrak{b}$ when $f$'s prefix is hashed to $\mathfrak{b}$.

To capture the essence of the flow-sampling algorithm

without excessive details, we make the following assumptions:
\begin{enumerate}
\item
Each packet in $S$ is sampled i.i.d. from distribution $(p_{f})_{f \in \mathcal{F}}$, that is, each packet belongs to some flow $f \in \mathcal{F}$ independently with probability $p_f$.
Consequently, each packet belongs to some prefix $r$ independently with probability $p_r = \sum_{f \in r} p_f$.
\item \label{assump:T}
Let $p_{f \mid \mathfrak{b}} = \frac{p_{f}}{\sum_{f' \in \mathfrak{b}} p_{f'}}$, $p_{r \mid \mathfrak{b}}$ can be similarly defined.
Only a flow $f$ with $p_{f \mid \mathfrak{b}}$ greater than some $p_{\text{min}}$ will get checked, where we think of $p_{\text{min}}$ as a fixed threshold depending on the inter-arrival time threshold $T$ and distribution $(p_{f})_{f \in \mathcal{F}}$.
\item \label{assump:C}
A flow is checked exactly $C+1$ packets at a time.
\end{enumerate}
Note that Assumption (\ref{assump:T}) is a way to approximate the effect of $T$, where we assume a low-frequency flow would soon be overwritten by some other flow on hash collision.
In contrast to Assumption (\ref{assump:C}), the flow sampling algorithm does \emph{not} immediately evict a flow record with $C+1$ packets, if there is no hash collision.

In this way, though $f$ is monitored beyond its original $C+1$ packets, once a hash collision occurs, the collided flow would seize $f$'s bucket.
By imposing Assumption (\ref{assump:C}), the heavier flows would likely benefit by getting more checks, while the smaller flows would likely suffer.
Empirically, the eviction scheme of the flow-sampling algorithm (\S~\ref{sec:algo:array:original}) achieves better performance in comparison to Assumption (\ref{assump:C}). \vspace{-0.2em}

Our main result is the following asymptotic rate at which a prefix is checked.

\begin{theorem} \label{thm:rate}
Define
\[
F_{\mathfrak{b}} \;:=\; \sizeof{\{f \in \mathfrak{b} : p_{f \mid \mathfrak{b}} \geq p_{\text{min}}\}},
\qquad
q_r \;:=\; \sum_{\substack{f \in r:\\ p_{f \mid \mathfrak{b}} \geq p_{\text{min}}}} p_f,
\]
the number of qualifying flows in bucket $\mathfrak{b}$ and the probability mass of qualifying flows in prefix $r$, respectively. For every $\eta > 0$,
\[
\Pr\!\left[\,r \text{ is checked at least } (1-\eta) \cdot \tfrac{\sizeof{S}\, q_r}{C\, F_{\mathfrak{b}}} \text{ times}\,\right] 
\to 1 \text{, as } \sizeof{S} \to \infty.
\]
\end{theorem}

The proof relies on a tight non-asymptotic bound, stated next.

\begin{lemma} \label{lem}
Given the total length of stream $\sizeof{S}$, distributions $(p_{f})_{f \in \mathcal{F}}$,

with the assumptions above, for a fixed hash function $h$ and any $\varepsilon, \delta \in (0,1)$, a prefix $r$ in bucket $\mathfrak{b}$ is checked at least $(1- \delta) t_1 p_{r \mid \mathfrak{b}}$ times with probability at least $1- e^{-p_{\text{min}} t_1 C F_{\mathfrak{b}} \cdot \frac{\varepsilon^2}{24}} - e^{-\frac{\varepsilon^2 \sizeof{S} \sum_{r \in \mathfrak{b}} p_r}{3}} - e^{-\frac{\delta^2 t_1 p_{r \mid \mathfrak{b}}}{2}}$, where $t_1 = \left\lfloor \frac{\sizeof{S} \sum_{r \in \mathfrak{b}} p_r}{(1+\frac{\varepsilon}{2}) C F_{\mathfrak{b}}} \right\rfloor$ and $p_{r \mid \mathfrak{b}} = \frac{\sum_{f \in r: p_{f \mid \mathfrak{b}} \geq p_{\text{min}}} p_f}{\sum_{f' \in \mathfrak{b}} p_{f'}}$.
\end{lemma}

\begin{proof}[Proof of Lemma~\ref{lem}]
Let $S_{\mathfrak{b}}$ the substream of $S$ that is hashed to $\mathfrak{b}$.
Given $\sizeof{S}$, the length $\sizeof{S_{\mathfrak{b}}}$ of substream $S_{\mathfrak{b}}$ is a random variable, $\mathbb{E} \sizeof{S_{\mathfrak{b}}} = \sizeof{S} \sum_{r \in \mathfrak{b}} p_r$, then by Chernoff bound,
\begin{equation} \label{ineq:upper_sizeof_S_b}
	\Pr[\sizeof{S_{\mathfrak{b}}} < (1-\varepsilon) \mathbb{E} \sizeof{S_{\mathfrak{b}}}]
	< e^{-\frac{\varepsilon^2 \mathbb{E} \sizeof{S_{\mathfrak{b}}}}{3}}
	= e^{-\frac{\varepsilon^2 \sizeof{S} \sum_{r \in \mathfrak{b}} p_r}{3}}.
\end{equation}

Let $t$ be a random variable denoting the number of checks in $\mathfrak{b}$.
Let random variable $X_{i,j}$ be the number of packets hashed to $\mathfrak{b}$ after seeing the $j$th packet till receiving the $(j+1)$st packet from the currently monitored flow, where $i \in [t]$ and $j \in [C]$.
$X_{i,j}$s are independent geometric random variables, and $X_{i,j} \sim Geo(p_{f_i \mid \mathfrak{b}})$, where $f_i$ is the flow under scrutiny during the $i$th check, by Assumption~\ref{assump:T}, $p_{f_i \mid \mathfrak{b}} \geq p_{\text{min}}$.
Next we look at $X = \sum_{i=1}^t \sum_{j=1}^C X_{i,j}$, the length of the substream in $\mathfrak{b}$ after $t$ checks,
\begin{align} \label{eqn:EX}
	\mathbb{E} X
	= \sum_{i=1}^t \sum_{j=1}^C \mathbb{E} X_{i,j}
	= \sum_{i=1}^t \sum_{j=1}^C \sum_{\substack{f \in \mathfrak{b}: \\ p_{f \mid \mathfrak{b}} \geq p_{\text{min}}}} p_{f \mid \mathfrak{b}} \cdot \frac{C}{p_{f \mid \mathfrak{b}}}
	= t C F_{\mathfrak{b}},
\end{align}
where $F_{\mathfrak{b}}$ is as defined in Theorem~\ref{thm:rate}.
By the Chernoff-type tail bound for independent geometric random variables (Theorem 2.1 in~\cite{janson2018tail}), for any $\varepsilon \in (0,1)$,
\begin{align} \label{ineq:upper_X}
	\Pr[X > (1+\frac{\varepsilon}{2}) \mathbb{E} X]
	< e^{-p_{\text{min}} \mathbb{E} X (\frac{\varepsilon}{2} - \ln{(1+\frac{\varepsilon}{2})})}
	\leq e^{-p_{\text{min}} t C F_{\mathfrak{b}} \cdot \frac{\varepsilon^2}{24}}.
\end{align}

Let $t_1$ be the largest $t$ such that $(1+\frac{\varepsilon}{2}) \mathbb{E} X < \mathbb{E} \sizeof{S_{\mathfrak{b}}}$, we have $t_1 = \left\lfloor \frac{\sizeof{S} \sum_{r \in \mathfrak{b}} p_r}{(1+\frac{\varepsilon}{2}) C F_{\mathfrak{b}}} \right\rfloor$.
Consider two events:
\begin{enumerate}[(i)]
\item
The number of checks $t$ on seeing $S_{\mathfrak{b}}$ is less than $t_1$.

Applying~\ref{ineq:upper_X} on $t_1$, we have that with probability at most $e^{-p_{\text{min}} t_1 C F_{\mathfrak{b}} \cdot \frac{\varepsilon^2}{24}}$, after seeing $(1 - \varepsilon) \mathbb{E} \sizeof{S_{\mathfrak{b}}}$ packets, the number of checks is at most $t_1$.
Together with~\ref{ineq:upper_sizeof_S_b}, by union bound,
\vspace{-0.5em}
\begin{equation} \label{ineq:event1}
	\Pr[t < t_1]
	< e^{-p_{\text{min}} t_1 C F_{\mathfrak{b}} \cdot \frac{\varepsilon^2}{24}} + e^{-\frac{\varepsilon^2 \sizeof{S} \sum_{r \in \mathfrak{b}} p_r}{3}}.
\end{equation}

\item
Prefix $r$ is checked less than $(1- \delta) t_1 p_{r \mid \mathfrak{b}}$ times.
By Chernoff bound, this event holds with probability at most $e^{-\frac{\delta^2 t_1 p_{r \mid \mathfrak{b}}}{2}}$.
\end{enumerate}
The Lemma follows from applying the

union bound over these two events.
\end{proof}

\begin{proof}[Proof of Theorem~\ref{thm:rate}]
Apply Lemma~\ref{lem} with $\varepsilon = \eta$ and $\delta = \eta/2$, and write $P_{\mathfrak{b}} := \sum_{r' \in \mathfrak{b}} p_{r'}$, so $P_{\mathfrak{b}} \cdot p_{r \mid \mathfrak{b}} = q_r$. Dropping the floor, $t_1 \geq \sizeof{S} P_{\mathfrak{b}}/((1+\eta/2) C F_{\mathfrak{b}}) - 1$. Using $(1-\eta/2)/(1+\eta/2) \geq 1-\eta$ for $\eta \in (0,1)$, the lemma's check lower bound is
\[
(1-\eta/2)\, t_1\, p_{r \mid \mathfrak{b}} \;\geq\; (1-\eta) \cdot \tfrac{\sizeof{S}\, q_r}{C\, F_{\mathfrak{b}}} \;-\; 1.
\]
Each of the three exponents in Lemma~\ref{lem} grows linearly in $\sizeof{S}$, so each error term vanishes as $\sizeof{S} \to \infty$; the additive $-1$ is absorbed by the unbounded growth of the main term.
\end{proof}

Counterintuitively, the proof of Lemma~\ref{lem} suggests hash collisions are in fact harmless in the flow-sampling algorithm, for a flow that is not too small (which corresponds to $p_{f \mid \mathfrak{b}}$ greater than some $p_{\text{min}}$ in Assumption~\ref{assump:T}).
To see that, suppose we add another heavy flow to bucket $\mathfrak{b}$, $\mathbb{E} \sizeof{S_{\mathfrak{b}}}$ would increase by some factor $x$, which means $\mathbb{E} X$ would increase by the same factor.
Since $F_{\mathfrak{b}}$ would only increase by $1$, if $F_{\mathfrak{b}}$ is large enough, by~\eqref{eqn:EX}, $t$ would also increase by roughly a factor of $x$, while $p_{f \mid \mathfrak{b}}$ decreases by roughly a factor of $x$.
Then $t \cdot p_{f \mid \mathfrak{b}}$ is about the same with or without the added heavy flow.
Therefore, colliding with heavy flows does not decrease the number of checks of a flow that is not too small, as long as the total number of flows in a bucket is large enough, which is usually the case in practice.

\section{Proof of \label{sec:appendixB}
Theorem~\ref{thm:no_underestimate}}

For each prefix $r$, let $X_r=(X_1^r,\ldots,X_{n_{\text{tot}}}^r)$ be the values of the reports, where $X_i^r$ is the value corresponding to the $i$-th Stage-1 report of prefix~$r$.

Assume, toward a contradiction, that there exists a prefix~$r$ that is \pheavy according to Stage~1, but is neither reported to the control plane nor resides in the bucket with $n_{\mathcal{P}}/n_{\text{tot}}\geq \beta$.

As $r$ is \pheavy according to Stage~1,
\[\sum_{i=1}^{n_{\text{tot}}} X_i^r \ge \beta \cdot n_{\text{tot}},\] where $n_{\text{tot}}$ is the total number of reports for~$r$.

Since $\beta>0$, at least one $X_i^r=1$, which implies that $r$ was admitted (at least once) into~$H$.
Let $I_1^r,\ldots,I_k^r$ denote the intervals during which~$r$ resides in~$H$; that is,
each~$I_j^r$ is a maximal contiguous subsequence of $X_r$ corresponding to reports processed while~$r$
occupies its bucket.

Because~$r$ was never reported, for each~$j$ (except possibly the last one $j=k$, in which $r$ may still reside in~$H$):
\[
\sum_{X_i^r\in I_j^r} X_i^r < \beta'\, |I_j^r| < \beta\,|I_j^r|.
\]
For the last interval~$I_k^r$, if $r$ still resides in~$H$, then $n_{\mathcal{P}}/n_{\text{tot}} < \beta$ by assumption, which also implies $\sum_{X_i^r\in I_k^r} X_i^r < \beta\,|I_k^r|$. 

Therefore
\[
\sum_{j=1}^{k} \sum_{X_i^r\in I_j^r} X_i^r <
\beta \sum_{j=1}^{k} |I_j^r| \le \beta\, n_{\text{tot}}.
\]
Every report with $X_i^r=1$ is admitted into~$H$ and hence belongs to some interval~$I_j^r$,
implying $\sum_{j=1}^k \sum_{X_i^r\in I_j^r} X_i^r = \sum_{i=1}^{n_{\text{tot}}} X_i^r $.
Thus, $\sum_{i=1}^{n_{\text{tot}}} X_i^r  < \beta n_{\text{tot}}$,
contradicting the assumption that prefix~$r$ is $\mathcal{P}$-heavy.

\section{Use of Generative AI}
We used Anthropic's Claude (via the Claude Code CLI) as an AI-assisted software engineering tool during development of the \sysName prototypes. Claude was used to assist with implementation support tasks including debugging, troubleshooting compiler and toolchain issues, writing auxiliary scripts, generating implementation scaffolding and repetitive support code, developing testing and measurement infrastructure, and supporting experimental automation across both the P4/Lucid Tofino and BlueField-3 implementations.
For the experimental evaluation, Claude was used primarily to help set up and debug the measurement environment, support data collection workflows, generate plotting scripts, and redraw several figures from author-provided sketches and specifications.
All architectural, algorithmic, methodological, and experimental decisions were made by the authors. All generated code, scripts, figures, and implementation artifacts were reviewed, modified, validated, and accepted by the authors, who take full responsibility for the correctness of the implementation and reported results.

\section{Artifact Availability}
\label{app:artifacts}

We will release the source code, build scripts, and reproduction tooling for \sysName: the BlueField-3 implementation (DOCA Flow + DPDK) and the Tofino Lucid prototype for \Path and \ooo. Reproducing the evaluation additionally requires the CAIDA Anonymized Internet Traces 2019~\cite{caida19}, which are distributed by CAIDA under their data-sharing agreement.

\section{Ethics Statement}

This work uses only the publicly available CAIDA Anonymized Internet Traces from 2019~\cite{caida19} for evaluation.
The dataset was obtained from CAIDA and analyzed in accordance with its terms of use.
This research does not involve the collection of personal data.
We are not aware of any ethical concerns arising from the methodology used in this study.

\end{document}